\documentclass[preprint,11pt,authoryear]{elsarticle}
\usepackage[a4paper,margin=1in]{geometry}
\usepackage{amsmath,amssymb}
\usepackage{booktabs}
\usepackage{etoolbox}
\usepackage[hidelinks]{hyperref}
\biboptions{sort}
\newcommand{\tablenote}[1]{\par\vskip6pt\begin{minipage}{0.92\textwidth}\footnotesize #1\end{minipage}}
\AtBeginEnvironment{table}{\setlength{\belowcaptionskip}{6pt}}

\begin{document}

\begin{frontmatter}

\title{VelPCA: a new method for stellar-stream detection using spatial PCA and local velocity coherence}

\author[a]{Harsh Singh\corref{cor1}}
\ead{astrophysicist1804@gmail.com}
\cortext[cor1]{Corresponding author}
\affiliation[a]{organization={Independent Researcher},
            city={Dehradun},
            state={Uttarakhand},
            country={India}}

\begin{abstract}
Stellar streams record how their host galaxy was assembled and can constrain its mass distribution, and their gaps can carry clues about dark matter substructure. These uses require knowing which stars belong to a stream. This is difficult because streams curve, vary in width and density, and lie among compact and widely spread debris. We present VelPCA, which selects stream-like structures by combining local spatial shape, measured with principal component analysis (PCA), with local velocity coherence. It follows bending structures without fitting orbits in an assumed potential. We compare it with PyMGC3's full-velocity modified great-circle cell (mGC3) method on the same eleven Bullock--Johnston stellar halos. VelPCA returns trails directly as separate components, whereas a PyMGC3 peak can collect a trail together with other material near the same orbital plane, and extracting it takes a separate step. The median dominant-progenitor fraction is 99.9--100 per cent for VelPCA components and 68.7--91.4 per cent for PyMGC3 peaks, and the difference remains for structures of similar size. VelPCA also selects elongated structures absent from PyMGC3. In Halos 02 and 08, for example, sixteen surviving satellites make up 39.3 and 24.7 per cent of the PyMGC3 catalogues, while VelPCA selects none of their tracers. In every halo, VelPCA contains a smaller fraction of very metal-poor, alpha-enhanced tracers, expected in these models to come mainly from phase-mixed debris. With unchanged settings, the same structural contrasts appear in two cosmological Aquarius halos. Thus mGC3 groups tracers by orbital plane, while VelPCA selects the structures themselves.
\end{abstract}


\end{frontmatter}

\section{Introduction}
\label{sec:introduction}

The stellar halo extends far beyond the main stellar body of a galaxy. Some of its stars were stripped from satellite galaxies and globular clusters by the tidal forces of the host. Such a contribution from satellites is predicted by hierarchical models of galaxy formation \citep{BullockJohnston2005}. We can use this debris to study how the galaxy was assembled. Much of this record is easier to interpret while the debris still has a clear structure. Even when the original system has been disrupted, the stars it lost may remain recognisable as a stellar stream, an elongated trail of tidally stripped stars \citep{Johnston2016,Helmi2020,BonacaPriceWhelan2025}. More than a hundred stellar streams have now been reported around the Milky Way \citep{BonacaPriceWhelan2025}, and their tracks have been compiled in public libraries \citep{Mateu2023}.

A dwarf galaxy or globular cluster may gradually lose stars as it moves through the tidal field of its host galaxy. Once stripped from the progenitor, these stars continue moving on orbits similar to that of their progenitor. The orbital periods of these stars are not exactly the same. Over time, the stars therefore spread out approximately along the orbit and may form a stream \citep{Johnston2016}. Because the stripped stars do not share a single orbit, the stream itself does not exactly trace one orbit \citep{SandersBinney2013}. The shape of the debris depends on the mass of the progenitor, its orbit and the time since stripping \citep{HendelJohnston2015}. Satellites on nearly radial orbits tend to leave debris in shells. Shells appear as broad, curved concentrations of stars, often near the turning points of the orbits. Satellites on less eccentric orbits tend to produce streams \citep{Johnston2016,HendelJohnston2015}. Other debris may become more widely distributed through the halo. With further mixing, spatial structures can become less distinct, while velocity correlations may remain and the chemical abundances of the stars can still carry information about their progenitor \citep{HelmiWhite1999,Font2006}. In the FIRE-2 cosmological simulations, surviving satellites, streams and phase-mixed debris differ in how extended they are in position and velocity \citep{Panithanpaisal2021}. Satellites are compact in both. Streams are extended in position but have a small local velocity extent. Phase-mixed debris is extended in both.

By studying the shapes of stellar streams and the velocities of their stars, we can constrain the gravitational potential of the host galaxy and learn how its mass is distributed. GD-1 in the Milky Way is one example where this approach has been used \citep{Koposov2010}. A nearby passing compact object can also disturb a stream, causing gaps or displacing stars from its main track over time, as investigated in models of GD-1 \citep{Bonaca2019}. Gaps and other disturbances in stellar streams can provide clues about dark matter substructure, although they can also have other causes \citep{AyazHasan2026,Pearson2017}. The Orphan stream is an example where the gravitational influence of the Large Magellanic Cloud can change both the path and motion of a stream \citep{Erkal2019}. Before such features can be interpreted, we need to know which stars belong to the stream and how they are distributed.

The stars belonging to a stream can be difficult to distinguish from the surrounding stellar halo. One reason is that they are often outnumbered by unrelated stars in the same region \citep{Mateu2011}. Another is that streams do not all have a simple, narrow shape. They can curve through the halo, have different widths, and show changes in density along their length \citep{Johnston2016,Shipp2018}. A dense section of a stream may resemble an isolated clump, while a diffuse section may be difficult to distinguish from more widely spread halo debris \citep{Kupper2008,Johnston2016}. In the Bullock--Johnston halos, many of the unbound structures beyond 100 kpc are shells \citep{Sanderson2017}. In one cosmological dark-matter simulation, most of the identified tidal-debris structures were classified as cloud-like rather than stream-like \citep{Elahi2013}. Nearby or overlapping structures can make it harder to tell which stars belong to the same stream \citep{Shipp2018}. Despite these difficulties, searches using colour and magnitude have revealed structures in wide-area surveys, including the SDSS Field of Streams and streams discovered in the Dark Energy Survey \citep{Belokurov2006,Shipp2018}. Distances and velocities help us separate populations that overlap on the sky, although uncertainties and missing measurements limit how well this can be done \citep{Mateu2011,MalhanIbata2018}. Even with complete position and velocity information in simulations, distinguishing an extended stream from nearby compact or diffuse debris remains a challenge. Substructure finders applied to the full phase space of simulations can split a diffuse stream into several groups. They can also return a stream together with its progenitor and shells as one group \citep{Elahi2011,Elahi2013}.

Different methods look for different signatures when they are searching for stellar streams. Photometric matched filters favour those stars whose properties match a selected stellar population \citep{Shipp2018}. Great-circle cell methods search for tidal streams as concentrations of stars along great circles. This works because a stream stays approximately in one plane in a nearly spherical potential. The modified method (mGC3) counts stars whose Galactocentric position and velocity vectors lie close to a common orbital plane \citep{Mateu2011,Mateu2017}. STREAMFINDER takes a different approach by looking for stars whose positions and motions are consistent with trial orbits calculated in an assumed Galactic potential \citep{MalhanIbata2018}. StarStream uses a particle-spray model to predict the debris of a known globular cluster in an assumed Galactic potential~\citep{Chen2025}. Via Machinae and SkyCURTAINs use machine-learning anomaly detection. They look for stars that are localised in proper motion and form line-like features on the sky. They do not assume a Milky Way potential \citep{Shih2022,Shih2024,Hallin2025,Sengupta2025}. Other methods group stars by clustering. One example is a friends-of-friends algorithm in the space of integrals of motion \citep{HelmideZeeuw2000}. The density-based group finder EnLink has been applied to a simulated stellar halo in the full six-dimensional phase space \citep{SharmaJohnston2009}. Another approach selects particles whose local velocity distribution stands out from that of the smooth halo \citep{Elahi2011}. Ridge-finding methods were developed for filaments of the cosmic web \citep{Chen2015}. They have been used to trace stellar debris from positions alone and to classify it as stream-like or shell-like \citep{Hendel2019}.

These methods have been successful, and each is suited to the signature it searches for, so their selections need not contain the same stars. Belonging to the same dynamical population does not by itself establish membership in one spatially resolved stream. For example, stars that share an orbital plane may belong to different streams, which then have to be separated with further information \citep{Mateu2017}. The Via Machinae searches target narrow streams. In these searches, the Sagittarius stream was too wide to be reconstructed as one structure \citep{Shih2024,Hallin2025}. Some candidates lie at the positions of globular clusters \citep{Hallin2025}. Conversely, shape alone cannot reliably separate structures that overlap in position. In the Bullock--Johnston halos, for example, proper motions can distinguish some structures that overlap on the sky \citep{Sanderson2017}. To study a resolved stream, we therefore need to examine both the shape of the selected population and the motions of its stars.

VelPCA is meant to complement these approaches. We ask whether local shape and local velocity information can recover individual, spatially resolved streams. Our aim is to find stars whose local distribution is more extended in one direction than in the other two. For example, a satellite may retain a compact remnant that remains gravitationally bound, while some of its stripped stars form an extended tidal tail \citep{Johnston2016}. In the FIRE-2 simulations, more than half of the surviving satellites at 50--200 kpc have tidal tails \citep{Shipp2023}. Both dense patches and more diffuse sections can belong to the same stream. Compact appearance alone does not establish that a patch is a bound remnant. Remnant and tail stars can have similar chemical abundances, so chemistry alone cannot tell us which stars are tail stars. A different problem arises for a population selected near a common plane: its stars may spread across a broad area without following one narrow path. We therefore measure the local three-dimensional shape. A stream can bend through the halo, so we look for local elongation, which can follow the stream as its direction changes. Information about the velocities of the stars helps us assess whether neighbouring parts of the debris belong together.

In VelPCA, we first use principal component analysis (PCA) \citep{Pearson1901} on spatial neighbourhoods at two scales. PCA gives the principal directions of the local distribution and the spread along each of them. In an elongated neighbourhood, most of the spread is along one direction. A sheet spreads across two directions. Like the ridge-finding methods above, this step uses the eigenvectors of a local matrix to find one-dimensional structure. Here, the matrix is the covariance of the neighbouring tracers in three dimensions. We then assess local velocity coherence using a model that allows the motion to change along a candidate. Checks on extent and continuity help us assess the resulting structures. The surrounding catalogue is searched for supported continuations, including along the curved parts. The procedure uses the position and velocity information without fitting an orbit in a prescribed potential. Progenitor identities and chemical abundances are used afterwards to examine the selected structures.

We apply the method to eleven Bullock--Johnston stellar halos \citep{BullockJohnston2005}. We benchmark VelPCA against full-velocity mGC3 in PyMGC3 \citep{Mateu2014} over the same radial range. We then repeat the comparison, with the same settings, on two stellar halos from the Aquarius simulations \citep{Springel2008,Cooper2010}, which are built in a different way.

We find that the two catalogues select very different sets of stars. Their joint chemical-abundance distributions also differ, although the difference is less visible in the metallicity distribution alone. In these halos, VelPCA selects resolved trails, while every PyMGC3 selection also includes debris spread across the halo, and most also include small dense concentrations. We first analyse the three-dimensional shape of the selected structures. We then use progenitor identifiers and joint chemical-abundance distributions to understand why the catalogues differ. Knowing the progenitor of a star does not necessarily tell us whether it belongs to a particular stream. Calibrated completeness and purity for the halo stream population would require independent stream-membership labels. Our tests use full simulated position and velocity information; any application to survey data would also require accounting for observational errors and missing measurements.

Section~\ref{sec:data} describes the Bullock--Johnston catalogues, the analysis sample and the progenitor and chemical information. Section~\ref{sec:method} presents the VelPCA method. Section~\ref{sec:results} compares the VelPCA and PyMGC3 catalogues, first in the Bullock--Johnston halos and then in the Aquarius halos. Section~\ref{sec:discussion} discusses the results and their limitations, and gives our conclusions. \ref{app:ninehalos} shows the other nine halos, and \ref{app:pymgc3} gives the PyMGC3 settings and the feature extraction.

\section{Data}
\label{sec:data}

\subsection{Bullock--Johnston stellar-halo catalogues}
\label{sec:data:catalogues}

We use the present-day ($z=0$) catalogues of eleven Bullock--Johnston stellar halos \citep{BullockJohnston2005,Robertson2005,Font2006}. These models follow the accretion and disruption of satellite galaxies around a Milky Way-type host. The satellites are evolved with N-body simulations in the growing gravitational potential of the host galaxy, and their stellar populations are modelled with semi-analytic prescriptions. Each halo has its own accretion history. The resulting populations in the catalogues include surviving satellites as well as debris at different stages of disruption. In this work, we study the accreted stellar component of these halos.

We use the native satellite files in Efficient Binary Format (EBF) provided with the Galaxia data distribution \citep{Sharma2011}. The positions and velocities are taken directly from these files. Each catalogue row corresponds to an N-body particle representing stellar material, which we refer to as a stellar tracer. These tracers carry stellar-population properties assigned by the simulation model rather than representing individually resolved stars. The analysis uses these tracers directly, without generating a synthetic survey of individual stars. The halo identifiers and the sizes of the analysis samples are given in Table~\ref{tab:data:shell_counts}.

\subsection{Analysis sample and coordinates}
\label{sec:data:sample}

The position $(x,y,z)$ and velocity $(v_x,v_y,v_z)$ of each tracer are expressed in the same Galactocentric frame, with the origin at the centre of the host galaxy. Positions are measured in kpc ($1\,\mathrm{kpc}=3.086\times10^{19}$~m) and velocities in $\mathrm{km\,s^{-1}}$. The three-dimensional distance from the host centre is
\begin{equation}
R=\sqrt{x^2+y^2+z^2}.
\label{eq:data:radius}
\end{equation}
We restrict the input population to
\begin{equation}
50<R\leq300\ \mathrm{kpc}.
\label{eq:data:shell}
\end{equation}
The inner limit of 50 kpc reduces crowding from overlapping structures near the host centre. The outer limit of 300 kpc avoids the very sparsely sampled outer regions, where local neighbourhoods can extend over large distances and include unrelated structures. These are working limits for this analysis, rather than physical boundaries of the stellar halo.

The radial cut is applied before stream detection. Both VelPCA and the full-velocity mGC3 benchmark use the source population in this shell. We use the simulation phase-space coordinates directly, without adding observational errors or applying colour and magnitude selections.

\begin{table}[tbp]
\centering
\caption{Number of input tracers in the $50<R\leq300$ kpc shell of each halo, before stream detection.}
\label{tab:data:shell_counts}
\begin{tabular}{lr}
\toprule
Halo & Input tracers, $N_{\rm shell}$ \\
\midrule
02 & 825,711 \\
05 & 411,755 \\
07 & 769,096 \\
08 & 766,271 \\
09 & 338,588 \\
10 & 965,450 \\
12 & 719,061 \\
14 & 1,132,131 \\
15 & 904,041 \\
17 & 748,056 \\
20 & 838,728 \\
\midrule
Total & 8,418,888 \\
\bottomrule
\end{tabular}
\tablenote{Each tracer is counted once, without mass or luminosity weights.}
\end{table}

We retain the satellite source-file index and the original row number of each tracer. Together they identify a source particle within a halo and allow the two selected catalogues to be matched by particle identity.

\subsection{Progenitor and chemical information}
\label{sec:data:metadata}

The source files also provide a progenitor identifier and the abundance labels $[\mathrm{Fe/H}]$ and $[\alpha/\mathrm{Fe}]$. We retain these quantities alongside the phase-space data. Progenitor identities are taken from the source metadata, separately from the file indices used to identify individual tracers. Neither the progenitor labels nor the chemical abundances enter the VelPCA selection.

The abundances were assigned within the chemical-evolution framework associated with the halo models \citep{Font2006}. This framework follows enrichment by Type II and Type Ia supernovae together with gas inflow and outflow in the satellite galaxies. We use these abundance labels to study the stellar populations in the selected catalogues. The abundances are assigned by the chemical-evolution model, so their distributions help us interpret the selections but do not provide an independent observational validation.

A progenitor identifier records common ancestry. A single progenitor can contribute a surviving bound remnant as well as stripped material in an extended tidal tail \citep{Johnston2016}. A shared identifier therefore does not establish membership of one resolved stream. The tail itself can contain both dense patches and more diffuse sections. In the catalogue comparisons, we first examine the spatial structure and then use progenitor membership and joint abundance distributions to interpret it. Progenitor labels are not stream-membership labels, so they cannot give a calibrated completeness or purity.

\section{The VelPCA method}
\label{sec:method}

VelPCA selects stream-like structures from the positions and velocities of the tracers. A stream can curve through the halo, and its velocity can change along it. The method therefore measures shape and velocity locally, among neighbouring tracers. Progenitor identities and chemical abundances are not used in the selection.

The method has four stages. Spatial PCA first selects tracers whose local distribution is elongated (Sections~\ref{sec:method:pca} and \ref{sec:method:spatialchecks}). Local velocity models then propose additional tracers, which must pass a local track check, and the combined sample is cleaned using positions and velocities (Section~\ref{sec:method:velocity}). Checks on extent and continuity then define a protected selection (Section~\ref{sec:method:protected}). Finally, the full radial sample, $50<R\leq300$ kpc, is searched for tracers that continue the selected structures in position and velocity (Section~\ref{sec:method:continuation}). All selected points are existing input tracers, and no orbit is fitted in an assumed potential.

\subsection{Two-scale spatial PCA}
\label{sec:method:pca}

Consider a tracer at position $\boldsymbol{x}_i$. Its local shape is measured from its 24 nearest neighbours and, separately, from its 96 nearest neighbours, excluding the tracer itself. Let $r_{k,i}$ be the distance to the farthest neighbour in a group containing $k$ tracers. Closer neighbours receive larger Gaussian weights. The weighted centre and covariance matrix are
\begin{align}
w_{ij}&=\exp\left[-\frac{1}{2}\left(\frac{|\boldsymbol{x}_j-\boldsymbol{x}_i|}{s_k r_{k,i}}\right)^2\right],\\
\overline{\boldsymbol{x}}_i&=\frac{\sum_jw_{ij}\boldsymbol{x}_j}{\sum_jw_{ij}},\qquad
\boldsymbol{C}_i=\frac{\sum_jw_{ij}(\boldsymbol{x}_j-\overline{\boldsymbol{x}}_i)(\boldsymbol{x}_j-\overline{\boldsymbol{x}}_i)^{\mathsf T}}{\sum_jw_{ij}}.
\end{align}
In these sums, $j$ runs over the $k$ neighbours of tracer $i$, and $\boldsymbol{x}_j$ is the position of neighbour $j$. The quantity $w_{ij}$ is its Gaussian weight, $\overline{\boldsymbol{x}}_i$ is the weighted mean position, and $\boldsymbol{C}_i$ is the spatial covariance matrix. Here $s_{24}=0.22$ and $s_{96}=0.45$ set how fast the weight falls with distance. Closer tracers get more weight, so the measured shape is less affected by other debris near the edge of the neighbourhood. The larger neighbourhood uses a wider weight. With the narrower one, its 72 farthest tracers would typically carry only about 4 per cent of the total weight in every halo, so most of this neighbourhood would hardly count. With $s_{96}=0.45$ they carry about half of it. The two scales therefore measure the shape over clearly different lengths. The exact values were chosen empirically. The weights depend on distance, not stellar mass. The covariance matrix measures how the neighbouring tracers are spread around their weighted centre. Its eigenvectors give the principal directions of that spread. The corresponding eigenvalues are ordered as $\lambda_1\geq\lambda_2\geq\lambda_3$. Dividing each eigenvalue by their sum gives
\begin{equation}
f_a=\frac{\lambda_a}{\lambda_1+\lambda_2+\lambda_3},\qquad a=1,2,3.
\label{eq:method:fa}
\end{equation}
Thus $f_1$ measures the fraction of the spread along the first principal direction. A large $f_1$ means that most of the spread is along one direction, as expected for a locally elongated feature. If the first and second eigenvalues are similar and the third is much smaller, the neighbourhood is more like a sheet. Later steps use the same symbols, $\lambda_a$ and $f_a$, for the eigenvalues and eigenvalue fractions of the spatial covariance of the group of tracers or cells examined in that step.

The shape is tested at each neighbourhood scale. Here $g_{12}$ is the minimum required difference $f_1-f_2$, and $q_{12}$ is the minimum required ratio $f_1/f_2$. A scale gives a stream vote when at least one of the following conditions is satisfied:
\begin{equation}
f_1-f_2\geq g_{12},\qquad f_1/f_2\geq q_{12}.
\label{eq:method:streamvote}
\end{equation}
These two conditions test how strongly the first direction differs from the second.

Each of these two thresholds changes with Galactocentric radius. For a threshold $T$, $T_{\rm in}$ is its value at $R\leq55$ kpc and $T_{\rm out}$ is its value at $R\geq120$ kpc. The threshold changes linearly between these radii:
\begin{equation}
T(R)=T_{\rm in}+\eta(R)(T_{\rm out}-T_{\rm in}),\qquad
\eta(R)=\min\left[1,\max\left(0,\frac{R-55\,\mathrm{kpc}}{65\,\mathrm{kpc}}\right)\right].
\end{equation}
The pairs $(T_{\rm in},T_{\rm out})$ are $(0.22,0.14)$ for $g_{12}$ and $(1.75,1.45)$ for $q_{12}$. The thresholds are stricter in the inner part of the radial range and looser in the outer part. Closer to the centre, debris from different progenitors overlaps more, so broad debris can appear locally elongated, and stricter thresholds reduce this. Farther out, tracers are sparser, so even a real stream can look less elongated, and looser thresholds keep faint outer streams. The linear change avoids a sudden jump at one radius. The radii and threshold values were chosen empirically.

The votes from the two scales are then combined. At $R\leq100$ kpc, both scales must give a stream vote. At $R\geq185$ kpc, a vote from either scale is enough. Between these radii, two votes are accepted directly. If only one scale gives a stream vote, the tracer is accepted only if at least one of the two criteria in Eq.~\eqref{eq:method:streamvote} exceeds its threshold by 0.15 or more. The requirement is therefore less restrictive at larger radii. In the inner part, where debris overlaps more, requiring agreement between the two scales reduces the chance that broad debris is selected, because a stream should appear elongated both locally and over a longer section. In the outer part, where tracers are sparser, a faint stream may be detected at only one scale. The rule between these radii is a compromise between the two. The radii and the margin were chosen empirically. Accepted tracers are called stream candidates.

\subsection{Density and component checks}
\label{sec:method:spatialchecks}

A dense group need not be a stream. The next checks examine the density around each tracer and the shape of connected groups. The local number density at tracer $i$ is denoted by $\rho_i$. To estimate it, we find the distance $r_{96,i}$ from that tracer to its 96th nearest neighbour in the input radial sample, excluding the tracer itself. Dividing the neighbour count by the volume of the sphere with this radius gives
\begin{equation}
\rho_i=\frac{96}{4\pi r_{96,i}^3/3},
\label{eq:method:density}
\end{equation}
in tracers per cubic kpc. The usual $k$-nearest-neighbour estimate uses $k-1=95$ instead of 96. Since $\rho_i$ is only compared with a percentile of the densities in the same radial bin, this constant factor does not change which tracers are selected.

Parts of a dense compact group can look locally elongated, so we require stronger elongation from stream candidates in the densest regions. Because the density falls with radius, densities are compared within radial bins, with edges at 50, 60, 80, 120, 160, 220 and 300 kpc. In each bin, we compute the 80th percentile of the tracer densities. A stream candidate at or above this value must also satisfy $f_1\geq0.78$ on the larger neighbourhood scale, meaning that at least 78 per cent of the local spread lies along the first direction. A dense stream, which is strongly elongated, passes this test, while dense candidates that are less elongated are removed from the stream candidates. Tracers below this density are not affected. The bin edges, the percentile and the value 0.78 were chosen empirically.

The next check works on connected groups, because a compact clump can look locally elongated near its edge even when the whole group is short and round. Each stream candidate is linked to any stream candidates among its three nearest neighbours in the full input catalogue. A graph is formed from these links, and each connected group is called a component. For each component, $L_a$ is the difference between the 95th and 5th percentiles of its coordinates along principal axis $a$. The ratio $A=L_1/\max(L_2,L_3)$ compares its extent along the first axis with the larger transverse extent. The check applies to components with a mean radius of at least 80 kpc, at least 20 tracers and $L_1\leq35$ kpc. Such a component is removed if $A\leq2.20$ or $f_1\leq0.78$, with $f_1$ computed for the whole component. The radius limit keeps this check away from the most crowded part of the radial range. The minimum of 20 tracers avoids a decision from only a few points. The length limit protects long streams. These values were chosen empirically.

The isolation check removes stream candidates that are far from other candidates. For each stream candidate, it measures the distance to its twelfth nearest other stream candidate. A tracer inside a coherent group has a small distance, while an isolated tracer has a large one. Points are retained when this distance is at or below the adopted percentile of the distance distribution. The percentile differs between halos, because the halos differ in tracer number and stream thickness (Table~\ref{tab:method:knn}). For each halo, it was set from the three-dimensional distribution before and after cleanup, as the least aggressive cut that removes isolated points without cutting extended structures.

\begin{table}[tbp]
\centering
\caption{Adopted percentile cut on the twelfth-neighbour distance among spatial stream candidates.}
\label{tab:method:knn}
\begin{tabular}{lrrrrrrrrrrr}
\toprule
Halo & 02 & 05 & 07 & 08 & 09 & 10 & 12 & 14 & 15 & 17 & 20 \\
\midrule
Percentile & 80 & 62 & 70 & 76 & 86 & 80 & 88 & 62 & 76 & 70 & 72 \\
\bottomrule
\end{tabular}
\tablenote{Other settings described here are shared across the eleven halos.}
\end{table}

A compact group that is not isolated can survive this cut, so a final island check follows. An eight-neighbour graph with a maximum link length of 10 kpc is built using only the remaining stream candidates. Its connected groups are called islands. An island is removed only when all of the following conditions hold. Its mean radius is at least 80 kpc, and it contains at least 20 tracers. It also has $L_1\leq12$ kpc, $A\leq1.60$ and $f_1\leq0.55$, with $f_1$ again computed for the island as a whole. Requiring all conditions makes this a cleanup of small, round residual islands, not a second selection of streams. These values were chosen empirically.

\subsection{Velocity support, track check and cleanup}
\label{sec:method:velocity}

The velocity of a stream can change along its length, for example along a curved path. This step therefore fits a local linear velocity field around tracers throughout the full radial sample, not only around members of the spatial selection. It proposes additional tracers, while every member of the spatial selection is kept at this stage. Around a query position $\boldsymbol{x}_0$, the model is
\begin{equation}
\widehat{\boldsymbol{v}}(\boldsymbol{x})=\boldsymbol{b}+\boldsymbol{G}(\boldsymbol{x}-\boldsymbol{x}_0).
\label{eq:method:velocity}
\end{equation}
Here $\boldsymbol{x}$ is the position of a neighbouring tracer and $\widehat{\boldsymbol{v}}(\boldsymbol{x})$ is the velocity predicted there. The vector $\boldsymbol{b}$ is the velocity at the query position, and the $3\times3$ matrix $\boldsymbol{G}$ describes how the velocity changes with position.

The model is fitted at three neighbourhood sizes, 32, 96 and 256 neighbours, within a maximum radius of 35 kpc. The smallest size is sensitive to narrow structure, and the largest tests whether a broader continuation exists. Let $r_{\rm fit}$ be the distance to the farthest spatially eligible neighbour, and $d$ the distance of a neighbour from the query position. Each neighbour has a Gaussian spatial weight $\exp[-(d/r_{\rm fit})^2/2]$, multiplied by a Tukey velocity weight \citep{BeatonTukey1974}. Spatial offsets are divided by $r_{\rm fit}$ for the fit. Ridge regularisation \citep{HoerlKennard1970}, with strength 0.005 times the larger of the weight sum and one, limits poorly constrained coefficients, such as the velocity change across a thin stream. The first Tukey weights use a velocity window of 100~km\,s$^{-1}$ around the query velocity. The fit is then repeated three times with weights based on the residuals, the differences between measured and predicted velocities. The Tukey cutoff for these weights is 3.5 times the current training scale (defined below), at most $3.5\times25$~km\,s$^{-1}$. A real velocity gradient therefore does not have to stay within the first window.

To test whether the fitted pattern holds beyond the tracers used to fit it, each neighbourhood is split into two parts. The split uses tracer row identifiers, so it is repeatable. A model is fitted to one part and tested on all spatially eligible tracers of the other part, including those outside the first velocity window. The roles of the parts are then reversed. For each training part, the training scale $\sigma_{\rm tr}$ is the median residual length of the active training members divided by 1.538. This number is the median length of a three-dimensional Gaussian vector with unit dispersion per component. The training scale is at least 3~km\,s$^{-1}$. Active members have a combined weight above 0.02. A validation tracer follows the model if its residual is at most $3\sigma_{\rm tr}$. Each fit needs an effective number of training members, $(\sum w)^2/\sum w^2$ over the combined weights $w$, of at least nine. It also needs at least six followers, and a validation fraction, the fraction of all validation tracers that follow, of at least 0.30. The validation scale is
\begin{equation}
\sigma_{\rm val}=\left[\frac{1}{3|F|}\sum_{j\in F}|\boldsymbol{v}_j-\widehat{\boldsymbol{v}}_j|^2\right]^{1/2},
\label{eq:method:valscale}
\end{equation}
where $F$ is the set of followers, $|F|$ is their number, $\boldsymbol{v}_j$ is the measured velocity of follower $j$ and $\widehat{\boldsymbol{v}}_j$ is the velocity predicted for it. The factor three gives a scale per velocity component, as for $\sigma_{\rm tr}$. The validation scale must be at most 1.8 times the training scale.

The working scale $\sigma$ of the query tracer is the largest of the two training and two validation scales, and it must be at most 25~km\,s$^{-1}$. Both fits must predict the query velocity within three of their own training scales, and their two predictions must agree within three times the larger training scale. The two fits are then averaged to give the local model of that neighbourhood size.

One valid neighbourhood size gives ordinary velocity support. A strong seed, which can start the growth described below, needs two strong sizes, so that one neighbourhood size alone cannot decide. A strong size needs a validation fraction of at least 0.45 and $\sigma\leq18$~km\,s$^{-1}$. A larger size counts towards support or seeds only if it has at least 25 per cent more spatially eligible neighbours within 35 kpc than the previous size. Otherwise, a capped neighbourhood that adds no new tracers would count as a second, independent check. When more than one size gives a valid model, the retained model maximises $p/\{[1+\sigma/(18\,\mathrm{km\,s^{-1}})](1+e/\sigma)\}$. Here $p$ is the smaller validation fraction, and $e$ is the larger query-velocity error of the two fits. The neighbourhood sizes, scales and fractions were chosen empirically.

Velocity-supported tracers are then linked into a graph. Each tracer examines its 48 nearest velocity-supported neighbours and keeps up to 12 acceptable links, closest first. A link must be at most 12 kpc long and lie within the fitted neighbourhood radius of both tracers. The local model of each tracer must also predict the velocity of the other within three times its own working scale. The links are combined into an undirected graph, so a tracer can end up with more than 12 links. Growth starts from strong seeds and from velocity-supported members of the spatial selection, and proceeds for at most 12 graph steps. Other tracers are admitted only if they have at least two links.

The connected groups of admitted tracers are then tested. A group that contains at least three members of the spatial selection is accepted as an extension of it. Any other group must be stronger on its own. It needs at least 30 tracers, three strong seeds and a largest extent of at least 8 kpc between the 1st and 99th percentiles along its principal axes. It also needs $\sqrt{\lambda_1/\lambda_2}\geq1.35$ for the whole group, or a median of at least 1.5 for the local values of its tracers. The local value of a tracer is $\sqrt{\lambda_1/\lambda_2}$ for the combined followers of the two validation parts at its retained neighbourhood size. It is set to one when fewer than six tracers follow. These limits were chosen empirically. The new tracers of accepted groups are proposed additions, which must still pass the following check.

\paragraph{Local track check for proposed additions}
Each proposed addition must lie on a locally elongated track in its own surroundings, whatever the size of its group. To make this fast, the full radial sample is grouped into cells of 1 kpc in position and 10~km\,s$^{-1}$ in velocity. Each occupied cell stores its tracer count, mean position, mean velocity and internal spatial covariance. For each cell containing a proposal, neighbourhoods of radius $r_{\rm p}=8$, 16 and 28 kpc are examined, with at most 2048 neighbouring cells. If this limit cuts a neighbourhood, $r_{\rm p}$ is reduced to just below the first omitted cell. A neighbouring cell is compatible if its mean velocity differs from that of the query cell by at most 90~km\,s$^{-1}$ and the cosine between their velocity directions is at least 0.5. The covariance of the compatible cells is weighted by tracer count and includes the covariance within each cell.

Let $h_{\rm p}=\max(\sqrt{\lambda_2},0.25\,\mathrm{kpc})$ be the transverse width from this covariance. A neighbourhood passes if it has at least eight compatible cells holding at least 24 tracers, $\sqrt{\lambda_1/\lambda_2}\geq1.55$ and $4\sqrt{\lambda_1}\geq8$ kpc. The mean position of the query cell must also lie within $2.5h_{\rm p}$ of the principal axis through the weighted mean. The tracers must also be more concentrated along this axis than around it. A central cylinder of radius $0.35r_{\rm p}$ and a surrounding annulus from $0.35r_{\rm p}$ to $0.70r_{\rm p}$, both with half-length $0.70r_{\rm p}$, are centred on the query cell and aligned with the axis. Let $n_{\rm in}$ and $n_{\rm out}$ be the tracer counts of the compatible cells whose mean positions lie in them. The annulus has three times the volume of the cylinder, so we require
\begin{equation}
\mathcal{C}_{\rm tube}=\frac{n_{\rm in}+1}{n_{\rm out}/3+1}\geq2,
\label{eq:method:tubecontrast}
\end{equation}
where the added constants regularise the ratio. Let $\delta_{\rm p}$ be the distance of the query cell from the axis in units of $h_{\rm p}$. If more than one radius passes, the chosen radius maximises $\min(\sqrt{\lambda_1/\lambda_2},20)\ln(1+\mathcal{C}_{\rm tube})/(1+\delta_{\rm p})$. Each proposed tracer must then itself lie within $2.5h_{\rm p}$ of the chosen axis, so a passing cell does not admit all its tracers. The radii, cell sizes and limits were chosen empirically.

\paragraph{Phase-space cleanup}
The spatial selection and the accepted additions are then cleaned together using positions and velocities. This step can remove tracers from both. The aim is to remove dense, broad regions whose velocities are not coherent, while keeping elongated regions and coherent streams that pass through them. For each tracer, up to 128 nearest tracers of this combined sample, including the tracer itself, are examined. Compatible neighbours have angular-momentum directions within $18^\circ$ ($1^\circ=\pi/180$~rad), velocity directions within $45^\circ$ and velocity differences of at most 80~km\,s$^{-1}$. Local PCA of the compatible neighbours gives their main direction. The tangent alignment is the absolute cosine between the velocity of the tracer and this direction. The velocity coherence is the length of the mean unit velocity of the compatible neighbours.

A tracer is a removal centre if it has at least 12 compatible neighbours, and if the 90th percentile of their distances is at least 2 kpc. Its tangent alignment must be below 0.75 and its coherence below 0.998. It also needs eight other such centres within 4 kpc, so an isolated local flag is not enough. One expansion step then adds tracers within 4 kpc of these centres that have at least 12 compatible neighbours and pass the weaker limits of 1.5 kpc, 0.90 and 0.9995. The flagged tracers are grouped into regions, using up to 16 neighbours per tracer and links of at most 4 kpc. A region is removed only if it holds at least 100 tracers and $\sqrt{\lambda_1/\lambda_2}<3$ for the whole region, so elongated regions are kept. These limits were chosen empirically.

\subsection{Extent, continuity and the protected selection}
\label{sec:method:protected}

The next checks test whether the structures in the cleaned catalogue are extended and continuous. They act only on this catalogue. The tracers are grouped into spatial cells of side 0.75 kpc, each represented by its mean position and velocity. Each cell is linked to those of its 16 nearest cells that are at most 5 kpc away. The two cells must also differ in mean velocity by at most 70~km\,s$^{-1}$, and the cosine between their velocity directions must be at least 0.8. Nearby cells are therefore connected only if they also move together. Each cell counts once in the shape measurements below, so dense patches do not dominate the shape of a group.

Distances are measured along the links of this graph, so a curved structure can be long even if its ends are close. For each connected group, two shortest-path sweeps give an approximate diameter and a representative path. The extent $D$ is the difference between the 95th and 5th percentiles of the graph distance from the endpoint found by the first sweep. For each cell, the distance from its mean position to the nearby segments of the path is measured, and $r_{90}$ is the 90th percentile of these distances. A group is accepted as a whole if it has at least 100 tracers and a length-to-width ratio $D/\max(2r_{90},1.5\,\mathrm{kpc})$ of at least five. A compact core that belongs to an accepted group is kept with it.

This path selection can miss broader or branching parts of a structure, so a recovery step follows. Only cells outside the path selection are tested. For each cell, neighbourhoods of 64, 256, 1024, 4096 and 8192 occupied cells within 35 kpc are examined. Only cells of the same graph group are used, and only groups with at least 20 cells and 100 tracers are tested. Compatible cells differ in velocity by at most 90~km\,s$^{-1}$ and have a velocity-direction cosine of at least 0.5. With at least 24 compatible cells, $\lambda_a$ and $f_1$ are computed with equal weight per cell. A neighbourhood size is valid if $\sqrt{\lambda_1/\lambda_2}\geq1.6$, $f_1\geq0.60$ and $4\sqrt{\lambda_1}\geq8$ kpc. A local linear velocity model, with ridge strength $\max(10^{-4}\lambda_1,10^{-8}\,\mathrm{kpc}^2)$, must also fit with a root-mean-square (RMS) residual of at most 60~km\,s$^{-1}$. Finally, the cell must lie within 1.5 widths of the local axis, where the width is $\max[\sqrt{\lambda_2+\lambda_3},0.25\,\mathrm{kpc}]$.

Recovery seeds need two adjacent valid sizes, with at least 25 per cent more compatible cells at the larger size. This prevents a capped neighbourhood repeated at two sizes from being counted twice. One filling step then adds cells with at least one valid size. Each of the three nearest seeds of such a cell must lie within 3 kpc and differ from it in velocity by at most 60~km\,s$^{-1}$. Filled cells cannot start further filling. A recovered region needs at least 20 cells, 100 tracers and an extent $D$ of at least 15 kpc, both with equal cell weights and with weights by tracer count. The path selection and the recovered regions together form the protected set $S_0$.

The path rule aims to keep structures with a dense core and visible tails, and to remove clump-like or diffuse material. The path and recovery settings were chosen empirically, by comparing three-dimensional images and the numbers of tracers kept or added. They are the same for all eleven halos.

\subsection{Supported continuation through the catalogue}
\label{sec:method:continuation}

The earlier checks can split a structure into pieces. The continuation step therefore searches the full radial sample for tracers that continue the structures of $S_0$ in position and velocity. Tracers removed by earlier steps can return here. Every member of $S_0$ is kept, but only extended groups can grow. These anchor groups are found in a graph of joint position and velocity cells of 1.25 kpc and 20~km\,s$^{-1}$, with the link rules of Section~\ref{sec:method:protected}. An anchor group needs at least 200 tracers of $S_0$ in at least 20 cells and an extent $D$ of at least 15 kpc.

In the first pass, each anchor cell gets a local model, fitted to up to 2048 cells within 36 kpc. These cells differ from it in velocity by at most 80~km\,s$^{-1}$ and have an angular-momentum direction cosine of at least 0.9. Let $\boldsymbol{e}$ be the principal direction of these cells, with equal weights, $\lambda_1$ the largest eigenvalue and $\ell=\max(\sqrt{\lambda_1},2\,\mathrm{kpc})$. The coordinate along the track is $u=(\boldsymbol{x}-\boldsymbol{c})\cdot\boldsymbol{e}/\ell$, where $\boldsymbol{c}$ is the mean position of the anchor cell. Position and velocity are fitted as quadratic functions of $u$, so the track can curve and its velocity can change along it:
\begin{equation}
\widehat{\boldsymbol{x}}(u)=\boldsymbol{c}+\sum_{j=0}^{2}\boldsymbol{\beta}_{x,j}u^j,
\qquad
\widehat{\boldsymbol{v}}(u)=\boldsymbol{v}_c+\sum_{j=0}^{2}\boldsymbol{\beta}_{v,j}u^j.
\end{equation}
Here $\boldsymbol{v}_c$ is the mean velocity of the anchor cell, and the vectors $\boldsymbol{\beta}_{x,j}$ and $\boldsymbol{\beta}_{v,j}$ are the fitted constant, linear and quadratic terms ($j=0,1,2$). The fits use ridge regularisation of 0.002 and robust weights based on the spatial residuals. About one third of the cells, chosen by cell index, are kept for validation. At least 12 training and eight validation cells are needed.

The 5th and 95th percentiles of $\ell u$ over the compatible cells define the fitted interval, which must span at least 8 kpc. The 90th-percentile spatial residual of the validation cells, $h$, must be at most 12 kpc, and the span must be at least $2.5\max(2h,1\,\mathrm{kpc})$. The 90th-percentile velocity residual must be at most 35~km\,s$^{-1}$. For the validation cells, the median absolute cosine between the track direction and the velocity must be at least 0.65. A valid model is refitted with equal weights on all its cells, keeping $h$ and the velocity residual from validation. Spatial residuals are measured at the projected coordinate of each cell.

A tracer not yet selected can be added if it lies within 18 kpc of the anchors. At least two of its 12 nearest valid models, each within 36 kpc, must accept it. A model accepts a tracer whose position lies within $\max(0.4\,\mathrm{kpc},1.05h)$ of the track at its projected coordinate. Its velocity must lie within 1.15 times the velocity residual, limited to 10--40~km\,s$^{-1}$, of the predicted velocity. The absolute cosine between its velocity and the track direction must be at least 0.65, and it may lie at most 2 kpc beyond the fitted interval. The position tolerance follows the fitted width, so a broad stream can remain broad. The search is run twice. In the second pass, the models are fitted to the anchors together with the first-pass additions, but the 18 kpc limit still refers to the anchors.

A separate gap branch looks for tracers in stretches of a track that lack supporting anchor cells. Along each first-pass model, the projected distance is divided into 1 kpc bins. A bin is occupied if it holds at least two compatible anchor cells within $\max(1.25h,0.4\,\mathrm{kpc})$ in position and 40~km\,s$^{-1}$ in velocity. Tracers that lie in a gap of 2--25 kpc between occupied bins are selected with the same distance limit, votes and tolerances, but without extension beyond the interval. The branch therefore selects only existing tracers inside such gaps. In these halos, every gap tracer was also an ordinary proposal. The branch lets them enter without the two checks below.

The ordinary additions are tested by two further checks. First, a path screen as in Section~\ref{sec:method:protected}, built only from the additions, accepts groups with at least 100 tracers and a length-to-width ratio of at least 2.5. Second, a cross-section check requires each addition to follow the width and velocity of the nearby anchors. It uses up to 256 anchor cells within 20 kpc. These cells differ from the addition in velocity by at most 50~km\,s$^{-1}$ and have an angular-momentum direction cosine of at least 0.9. At least 16 such cells are needed. Quadratic position and velocity tracks are fitted to these cells along the velocity direction of the addition, with robust weights. The robustly weighted RMS residuals of these fits give a spatial width $h_{\rm loc}$ and a velocity width. At the addition, the fitted position must lie within $\max(0.5\,\mathrm{kpc},1.6h_{\rm loc})$ of its position, and the fitted velocity within twice the velocity width of its velocity, limited to 10--35~km\,s$^{-1}$. In addition, at least three compatible cells must lie beyond 0.75 kpc on each side of the addition, along its velocity direction. Otherwise, the nearest anchor cell must be within 3 kpc.

Additions that pass the cross-section check with support on both sides, and lie at least 0.75 kpc from the nearest anchor cell, form $S_{\rm two}$. Let $S_{\rm path}$ and $S_{\rm local}$ be the additions that pass the path screen and the cross-section check, and $S_{\rm gap}$ the additions from the gap branch. The final selection is
\begin{equation}
S_{\rm VelPCA}=S_0\cup S_{\rm two}\cup(S_{\rm path}\cap S_{\rm local})\cup S_{\rm gap}.
\end{equation}
No member of $S_0$ is removed. The settings of this stage were chosen empirically and are the same for all eleven halos. Section~\ref{sec:discussion} tests how much the selection changes when the settings of VelPCA are varied, one at a time and all together.

\subsection{Implementation}
\label{sec:method:implementation}

VelPCA is written in Python and uses the packages NumPy, SciPy, pandas and scikit-learn; the figures were made with Matplotlib. Most of the code for the method, the analysis and the figures was written with generative AI tools under the author's direction: ChatGPT (OpenAI; GPT-5 to GPT-6.3 Astra) and Claude (Anthropic; Claude Opus 5.5). The author designed the method and the tests, tested the code and personally checked its outputs. Every figure is plotted by this code directly from the simulation data and the two catalogues.

\section{Results}
\label{sec:results}

\subsection{Benchmark setup and catalogue membership}
\label{sec:results:benchmark}

We compare the final VelPCA catalogue with the full-velocity mGC3 selection produced by PyMGC3 \citep{Mateu2011,Mateu2014}. Both methods use the same input tracers in the $50<R\leq300$ kpc shell.

A PyMGC3 peak contains all tracers whose positions and velocities lie within the adopted tolerances of one detected pole. It is a grouping in the pole-count map, rather than a spatially connected structure. One peak can contain two or more streams, a large amount of diffuse material, or no stream at all. A tracer can belong to more than one peak. Here native membership means this peak membership, before any feature extraction.

Final VelPCA components are the connected groups of the final catalogue in a cell graph built as for the path screen in Section~\ref{sec:method:protected}, using 0.75 kpc spatial cells, the 16 nearest other occupied cells, and links with cell separation at most 5 kpc, mean-velocity difference at most 70~km\,s$^{-1}$ and mean-velocity direction cosine at least 0.8.

The Halo 02 examples use short labels. A label C followed by a number, such as C5, denotes a VelPCA component. The 39 VelPCA components of Halo 02 are numbered in order of decreasing tracer count, so C5 is the fifth-largest component. A label P followed by a number, such as P6, denotes a native PyMGC3 peak. It keeps the number of the peak in the PyMGC3 peak list; Halo 02 has 16 peaks, and these numbers do not rank them by size. P6\_trail denotes the trail extracted from peak P6 (Section~\ref{sec:results:structures}); it is the only extracted feature used for the Bullock--Johnston halos. Progenitor numbers, such as progenitor 17, are the progenitor identifiers in the source files (Section~\ref{sec:data:metadata}).

The PyMGC3 settings and the position-only extraction procedure are given in \ref{app:pymgc3}. Table~\ref{tab:results:eleven_halos} and the whole-halo figures use the native peak memberships unchanged; the extracted feature is used only in the close-up example.

Table~\ref{tab:results:eleven_halos} gives the catalogue sizes and their overlap, matched by particle identity. Across the eleven halos, VelPCA selects 1,071,920 tracers and PyMGC3 selects 1,570,210. They share 308,170 tracers, corresponding to 28.75 per cent of the VelPCA selection and 19.63 per cent of the PyMGC3 selection. Thus the two methods select substantially different memberships from the same input population. A larger catalogue alone does not tell us whether it contains more resolved streams; the spatial distribution of its members must be examined.

For each structure, either a VelPCA component or a PyMGC3 peak, we count its tracers by progenitor. The dominant-progenitor fraction is the count from its largest progenitor divided by the structure's total tracer count. For example, 2,810 of the 2,823 tracers in C9 come from progenitor 27, giving 99.54 per cent. In each halo, this fraction is calculated separately for every VelPCA component with at least 200 tracers and for every PyMGC3 peak, all of which already meet that size threshold. The table gives the median of these fractions for each method separately; the two methods are never pooled.

\begin{table}[tbp]
\centering
\caption{Catalogue comparison for the eleven halos.}
\label{tab:results:eleven_halos}
\small
\setlength{\tabcolsep}{4pt}
\begin{tabular}{lrrrrrrrrr}
\toprule
 & & & & \multicolumn{2}{c}{Shared [\%]} & \multicolumn{2}{c}{Top five [\%]} & \multicolumn{2}{c}{\shortstack{Median dominant\\progenitor [\%]}} \\
\cmidrule(lr){5-6}\cmidrule(lr){7-8}\cmidrule(lr){9-10}
Halo & $N_V$ & $N_P$ & $N_\cap$ & VelPCA & PyMGC3 & VelPCA & PyMGC3 & VelPCA & PyMGC3 \\
\midrule
02 & 121,840 & 154,403 & 28,944 & 23.8 & 18.7 & 80.3 & 40.9 & 100.0 & 84.4 \\
05 & 89,928 & 77,904 & 28,999 & 32.2 & 37.2 & 68.6 & 62.9 & 100.0 & 91.4 \\
07 & 73,771 & 91,333 & 9,389 & 12.7 & 10.3 & 62.7 & 59.0 & 100.0 & 86.9 \\
08 & 97,517 & 133,291 & 32,255 & 33.1 & 24.2 & 49.5 & 52.6 & 100.0 & 75.7 \\
09 & 52,541 & 69,283 & 23,475 & 44.7 & 33.9 & 92.8 & 75.0 & 99.9 & 88.3 \\
10 & 111,829 & 194,511 & 18,646 & 16.7 & 9.6 & 73.3 & 54.3 & 100.0 & 82.0 \\
12 & 93,263 & 113,140 & 16,849 & 18.1 & 14.9 & 69.0 & 40.2 & 100.0 & 82.4 \\
14 & 58,620 & 200,226 & 9,991 & 17.0 & 5.0 & 63.0 & 40.1 & 100.0 & 68.7 \\
15 & 156,263 & 252,862 & 69,032 & 44.2 & 27.3 & 67.0 & 43.6 & 100.0 & 79.7 \\
17 & 64,260 & 128,153 & 19,518 & 30.4 & 15.2 & 70.1 & 37.7 & 100.0 & 75.7 \\
20 & 152,088 & 155,104 & 51,072 & 33.6 & 32.9 & 60.1 & 45.1 & 100.0 & 79.6 \\
\midrule
Total & 1,071,920 & 1,570,210 & 308,170 & 28.75 & 19.63 &  &  &  &  \\
\bottomrule
\end{tabular}
\tablenote{$N_V$ and $N_P$ are the unique-tracer counts for VelPCA and PyMGC3; $N_\cap$ is the number of shared tracers. The top-five share is the fraction of each catalogue contributed by its own five largest progenitors. The last two columns give separate per-halo medians of the dominant-progenitor fraction defined in the text, using VelPCA components with at least 200 tracers and all PyMGC3 peaks. The total row sums counts and gives the corresponding shared fractions; it does not average the progenitor diagnostics.}
\end{table}

The progenitor columns describe two different properties. For the top-five share, we rank progenitors by their contributions to each entire catalogue and sum the five largest contributions. Its mean over halos is 68.8 per cent for VelPCA and 50.1 per cent for PyMGC3. VelPCA has the higher share in ten of the eleven halos; Halo 08 is the exception. The median dominant-progenitor fractions range from 99.9 to 100.0 per cent for VelPCA and from 68.7 to 91.4 per cent for PyMGC3. We use the median to reduce the influence of a small structure with an unusual fraction. The unweighted means over the same structures give the same picture, ranging from 96.0 to 100.0 per cent for VelPCA and from 65.9 to 87.7 per cent for PyMGC3 across the eleven halos. VelPCA components are smaller than PyMGC3 peaks, with median sizes of 1,213 and 7,778 tracers over all halos, so we also compared structures of similar size. In each size range that contains both components and peaks (1,000--3,000, 3,000--10,000 and more than 10,000 tracers), the median dominant-progenitor fraction is 100.0 per cent for VelPCA components and 64.3, 76.4 and 89.0 per cent for PyMGC3 peaks. The difference therefore does not come from the smaller size of the VelPCA components. The final VelPCA catalogues contain 507 connected components, of which 327 meet the 200-tracer threshold. These are graph components rather than an independently established count of physical streams. The progenitor fractions describe common ancestry, while the following comparisons examine what shape that material takes.

\subsection{Whole-halo spatial morphology}
\label{sec:results:whole_halo}

\begin{figure}[tbp]
\centering
\includegraphics[width=\textwidth]{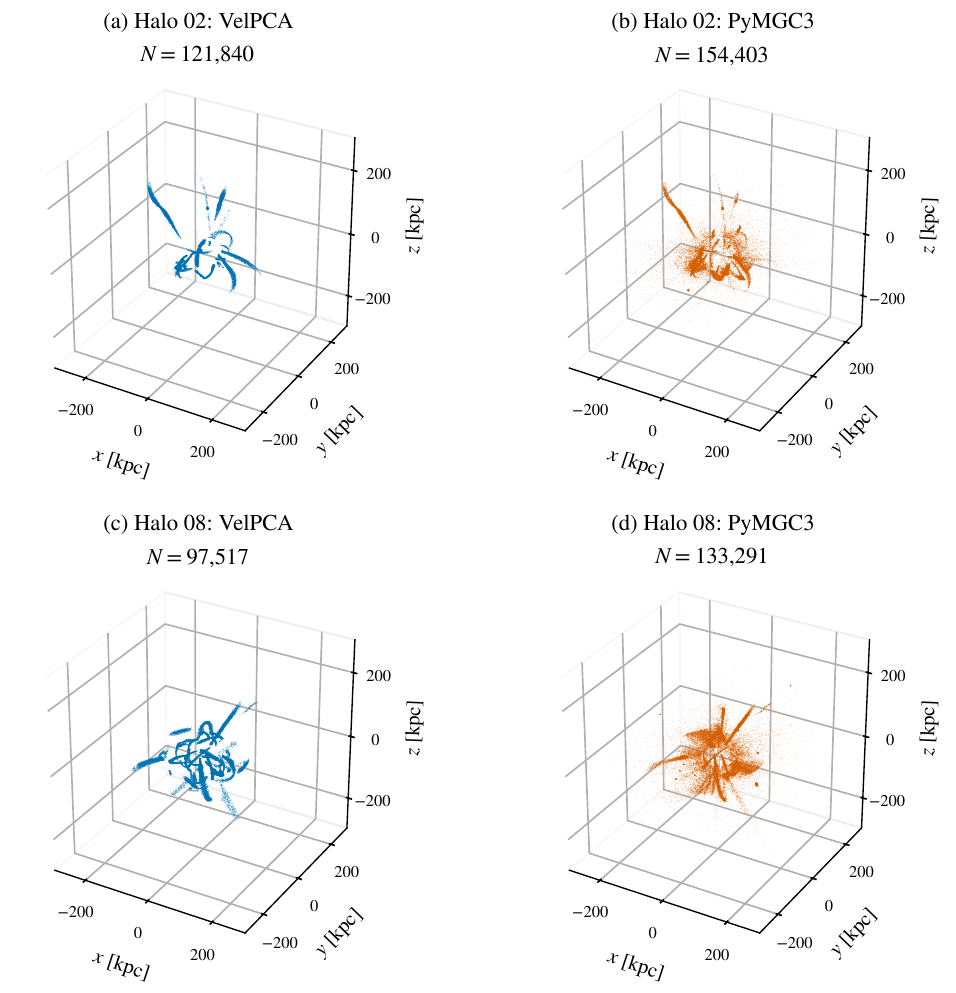}
\caption{Full three-dimensional selections in Halo 02 and Halo 08. Every selected tracer is plotted, with identical axes and viewing directions across the four panels. VelPCA is blue and PyMGC3 is orange. The catalogues are not thinned to equal counts. These views show the complete selections; later figures examine individual structures at smaller scales.}
\label{fig:results:whole_halo}
\end{figure}

Fig.~\ref{fig:results:whole_halo} shows the complete selections for Halo 02 and Halo 08, the two halos used for the close-up examples in the following subsections. Each pair uses the same viewing direction and physical scale.

VelPCA returns the selected material as separate connected components. Many of them are extended trails that can bend through the halo. Some also contain the still-bound core of the progenitor whose stripped trail they follow (Section~\ref{sec:results:compact}).

PyMGC3 also selects elongated structures, but its peaks contain two other kinds of material as well. The first is compact concentrations that remain compact in every projection. The sixteen such bodies examined in Section~\ref{sec:results:compact} are surviving satellites without a stripped tail. They hold 39.3 per cent of the Halo 02 PyMGC3 catalogue and 24.7 per cent of the Halo 08 PyMGC3 catalogue, and VelPCA selects none of their tracers. The second is material spread over a large region near the plane of a pole, without forming a narrow trail. Because a peak is not split into these parts, a trail inside a peak has to be separated afterwards, as Section~\ref{sec:results:structures} shows for P6. The spread material is discussed further with the upper abundance band in Section~\ref{sec:results:upper}. In some places these populations overlap in projection, so the full-halo view is a starting point for closer inspection rather than a classification of every visible feature.

Full-halo views of the other nine halos, made in the same way, are shown in \ref{app:ninehalos} and give the same picture. VelPCA returns separate trails, while every PyMGC3 selection also contains material spread widely through the halo, and most also contain small dense concentrations.

\subsection{Individual structures}
\label{sec:results:structures}

\begin{figure}[p]
\centering
\includegraphics[width=\textwidth,height=.86\textheight,keepaspectratio]{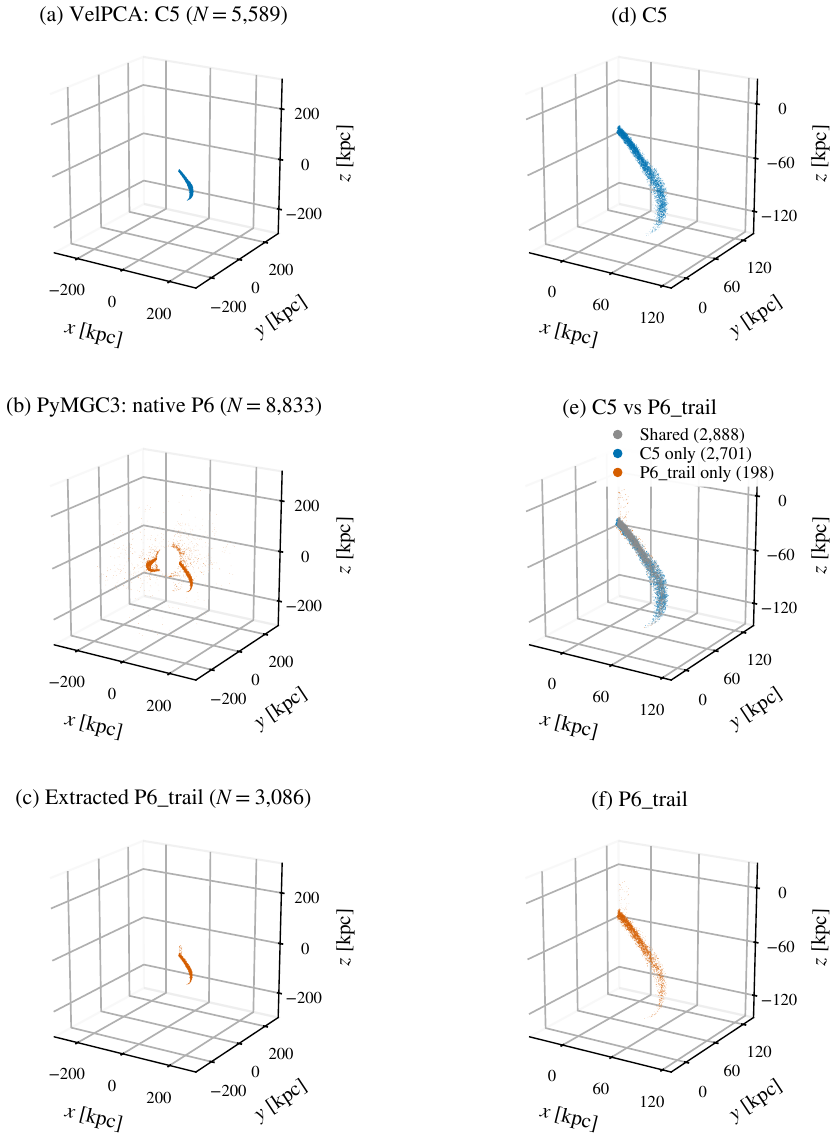}
\caption{Halo 02 curved trail. Panels (a), (b) and (c) show VelPCA component C5, the complete native PyMGC3 peak P6 and the feature P6\_trail extracted from that peak in a separate step, respectively, on common three-dimensional axes. Panels (d) and (f) show C5 and P6\_trail on axes zoomed in on the trail. Panel (e) compares their tracer memberships on the same axes. Grey tracers belong to both, blue tracers only to C5 and orange tracers only to P6\_trail. The legend gives the counts. All panels use the same viewing angle. Every tracer of C5 and P6\_trail lies inside the zoom.}
\label{fig:results:curved}
\end{figure}

\paragraph{A curved structure and its native PyMGC3 peak}
Fig.~\ref{fig:results:curved} shows the same curved trail in Halo 02 as each method returns it. VelPCA returns the trail directly as one component, C5, with 5,589 tracers, of which 99.93 per cent come from progenitor 17 (panel a). In PyMGC3 the trail is only part of the native peak P6, which contains 8,833 tracers and has a progenitor-17 fraction of 86.0 per cent (panel b). Since a peak collects all tracers that agree with one pole, P6 also contains material spread through the halo. Of its tracers, 5,941 are not in C5, and 5,671 of these lie more than 20 kpc from C5. Of these 5,941 tracers, 4,709 come from progenitor 17 and 1,232 from other progenitors. The peak therefore groups the trail with other debris of the same progenitor and with unrelated tracers, and does not give the trail as a separate structure.

To obtain the trail from PyMGC3, a separate extraction step is needed (\ref{app:pymgc3}). The extracted feature P6\_trail (panel c) contains 3,086 tracers, with 97.93 per cent from progenitor 17. This step is not part of PyMGC3.

Panel (e) compares the tracer memberships of C5 and P6\_trail, shown separately in panels (d) and (f) on the same axes. P6\_trail shares 2,888 tracers with C5. Only 198 P6\_trail tracers are absent from C5, whereas 2,701 C5 tracers are absent from P6\_trail. The shared tracers form the centre of the curved trail. The C5-only tracers lie along its whole length and are most numerous in the broader part at its lower end: the lowest fifth of the C5 tracers along the trail contains 1,118 C5 tracers but only 378 P6\_trail tracers over the same stretch. At the upper end, 30 P6\_trail tracers continue beyond C5.

\begin{figure}[tbp]
\centering
\includegraphics[width=\textwidth]{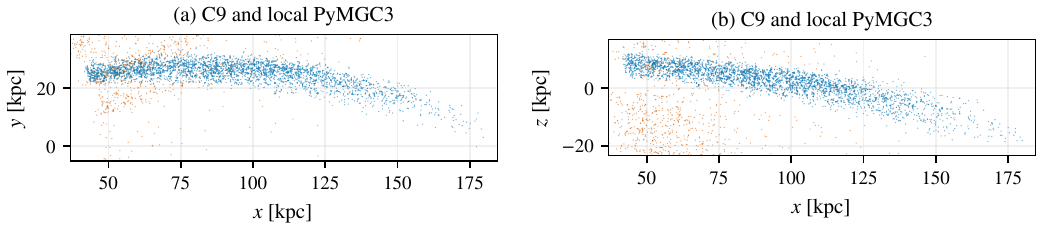}
\caption{Halo 02 component C9, absent from PyMGC3. Panels (a) and (b) show the $x$--$y$ and $x$--$z$ projections of C9 (blue) and of the PyMGC3 tracers inside its three-dimensional bounding box enlarged by 5 kpc (orange).}
\label{fig:results:recovery}
\end{figure}

\paragraph{An extended component absent from PyMGC3}
Halo 02 component C9 presents a different kind of disagreement. It contains 2,823 tracers, including 2,810 from progenitor 27, giving a dominant-progenitor fraction of 99.54 per cent. None of its 2,810 progenitor-27 tracers occurs in the PyMGC3 catalogue. Fig.~\ref{fig:results:recovery} shows that the selected component forms an extended trail, even where other PyMGC3 material lies nearby in projection. The combined PyMGC3 catalogue contains only three progenitor-27 tracers in the whole halo, and the nearest of them is more than 106 kpc from the progenitor-27 members of C9. The nearby orange points therefore do not recover the same progenitor.

\subsection{The sixteen compact objects}
\label{sec:results:compact}

\begin{figure}[tbp]
\centering
\includegraphics[width=\textwidth]{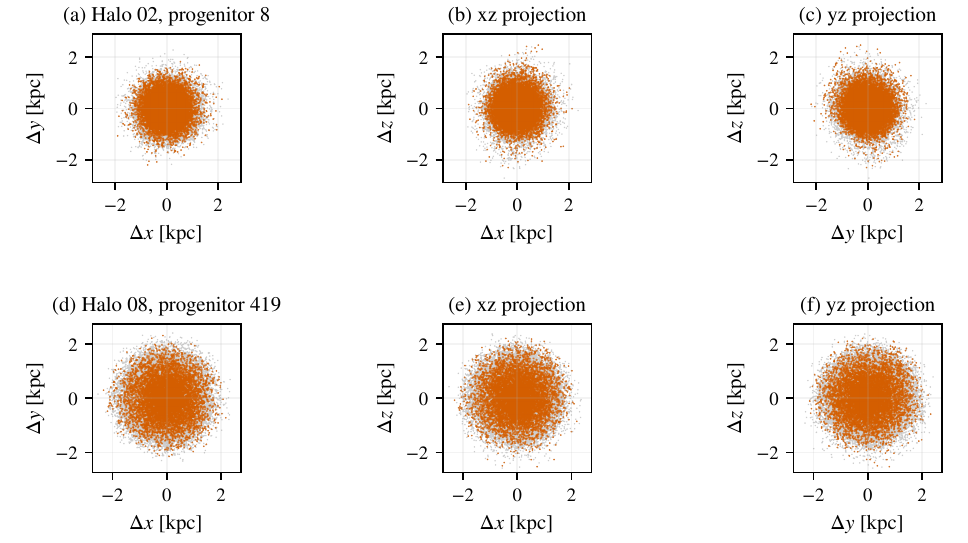}
\caption{Two of the sixteen compact objects: progenitor 8 in Halo 02 and progenitor 419 in Halo 08. Each row shows three orthogonal projections about the corresponding object centre, with equal physical scales; $\Delta x$, $\Delta y$ and $\Delta z$ are offsets from the centre of the compact mask. Grey points are all tracers inside the fixed three-dimensional compact mask; orange points, drawn on top, are the PyMGC3 members inside that mask. PyMGC3 holds 30 and 16 per cent of the tracers in these two masks, and VelPCA contains none. The compact shape is judged from positions alone; the binding labels are examined separately in the text.}
\label{fig:results:compact}
\end{figure}

Some of the concentrated features in the full-halo PyMGC3 views remain compact in all three spatial projections. We examined seven such objects in Halo 02 and nine in Halo 08. Each object was located with a density rule applied to the complete radial sample of its halo, and its boundary, which we call its mask, was measured with three-dimensional density connectivity~\citep{Ester1996}. The baseline masks use a linking scale of 0.5 kpc and a minimum local count of 12 tracers within this distance, including the tracer itself. Fig.~\ref{fig:results:compact} shows two representative objects. Their nearly round appearance persists across the three projections, distinguishing them from an extended trail viewed along its length.

The original simulation records provide the dynamical evidence. Their first-unbinding time is zero for a tracer that remains bound and negative for a stripped tracer. A small number of records have positive values, which the original catalogue documentation does not explain; these are counted as neither bound nor stripped. Particle identities were checked before these labels were joined to the selected particles.

Table~\ref{tab:results:compact} lists the sixteen objects. Their masks contain 93,642 PyMGC3 tracers: 60,660 in Halo 02 and 32,982 in Halo 08, or 39.3 and 24.7 per cent of the respective PyMGC3 catalogues. Of these, 93,634 are still bound (60,653 in Halo 02 and 32,981 in Halo 08); the other eight are stripped tracers of other progenitors, seven in Halo 02 and one in Halo 08. VelPCA contains no tracers in any of the sixteen masks, and this also holds at linking scales of 0.2 and 1.0 kpc. Each whole progenitor, counting all of its tracers at all radii, is also compact: along its longest axis, the central 90 per cent of its tracers spans at most 5 kpc. These bodies are therefore surviving satellites that have not formed a stripped tail in the simulation.

\begin{table}[tbp]
\centering
\caption{The sixteen compact objects, ordered by $N_P$ within each halo.}
\label{tab:results:compact}
\small
\begin{tabular}{lrrr}
\toprule
Halo & Progenitor & $N_P$ & $N_V$ \\
\midrule
02 & 8 & 16,922 & 0 \\
02 & 9 & 9,577 & 0 \\
02 & 16 & 8,753 & 0 \\
02 & 1 & 8,468 & 0 \\
02 & 14 & 7,874 & 0 \\
02 & 3 & 6,832 & 0 \\
02 & 6 & 2,234 & 0 \\
\midrule
08 & 419 & 8,049 & 0 \\
08 & 421 & 5,139 & 0 \\
08 & 427 & 3,989 & 0 \\
08 & 420 & 3,803 & 0 \\
08 & 423 & 3,484 & 0 \\
08 & 416 & 2,734 & 0 \\
08 & 428 & 2,441 & 0 \\
08 & 418 & 1,749 & 0 \\
08 & 426 & 1,594 & 0 \\
\midrule
Total & & 93,642 & 0 \\
\bottomrule
\end{tabular}
\tablenote{The progenitor label identifies the dominant progenitor of each object. $N_P$ and $N_V$ are the PyMGC3 and VelPCA tracers inside each fixed compact mask, not in entire progenitors or entire PyMGC3 peaks.}
\end{table}

The zero count is specific to these sixteen bodies, whose progenitors have no stripped tail. VelPCA does select still-bound tracers elsewhere, but only where they form the core of a satellite that is attached to its own stripped trail. All 69,269 still-bound VelPCA tracers in Halo 02 and all 6,064 in Halo 08 lie in seven such components, four in Halo 02 and three in Halo 08. In each of them the still-bound core is compact, with 90 per cent of its tracers within 3.1 kpc of its centre, while the same component holds a stripped trail of the same progenitor that extends 40 to 185 kpc from the core. The still-bound tracers selected by VelPCA are part of extended trails, not isolated compact bodies. The result here therefore concerns the sixteen compact bodies without tails, rather than a universal rejection of bound material.

The dominant-progenitor fractions of the sixteen objects are close to unity. Thus common ancestry alone does not separate these compact bodies from extended trails. What separates them is the shape and stripping record of each whole progenitor.

\subsection{Progenitor membership and chemical distributions}
\label{sec:results:chemistry}

The progenitor statistics in Table~\ref{tab:results:eleven_halos} show that VelPCA components commonly draw most of their members from one progenitor. A high fraction does not mean that a component contains all of that progenitor. The same progenitor can contribute a compact body, one or more tails and more widely spread debris. A PyMGC3 peak can include several of these populations, while a connected VelPCA component may follow only part of them. The individual examples in Sections~\ref{sec:results:structures} and~\ref{sec:results:compact} show why the progenitor fractions must be read together with the spatial distribution.

\begin{figure}[tbp]
\centering
\includegraphics[width=\textwidth]{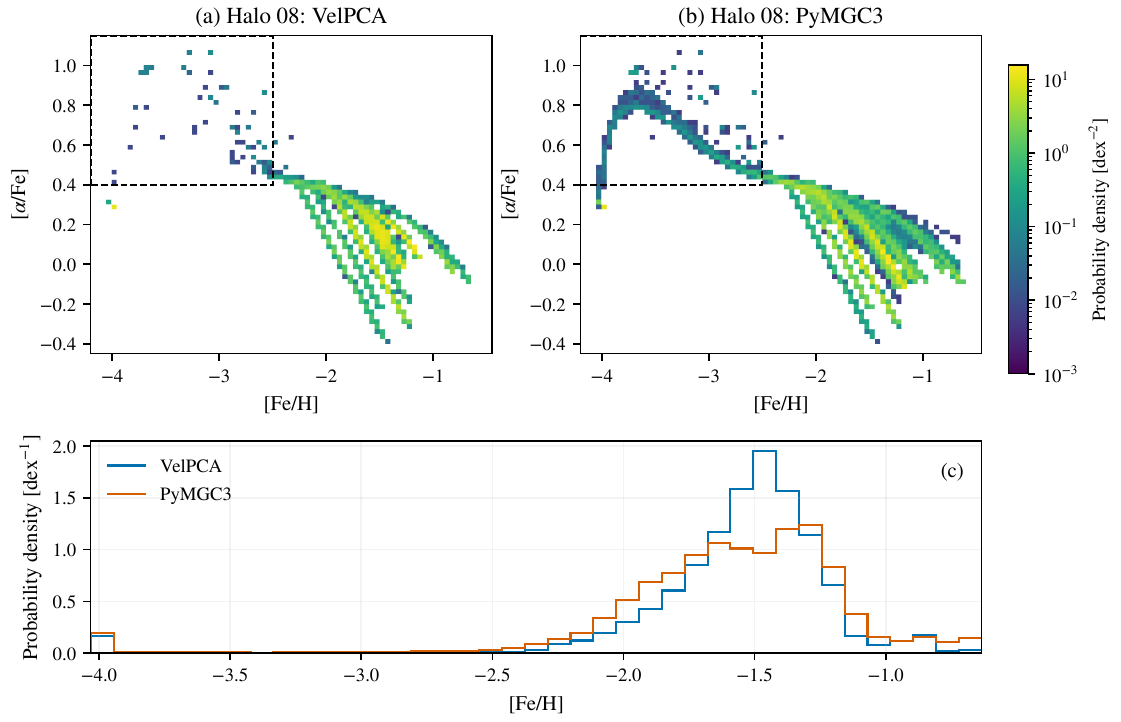}
\caption{Halo 08 joint abundance distributions for VelPCA and PyMGC3 selections, with the normalised metallicity distributions below. The upper panels use identical bin edges and a shared logarithmic probability-density scale; each catalogue integrates to one. The dashed box marks $[\mathrm{Fe/H}]<-2.5$ and $[\alpha/\mathrm{Fe}]>0.4$, examined in Section~\ref{sec:results:upper}. The lower panel uses the same 39 metallicity bins for both catalogues. Each tracer has unit weight.}
\label{fig:results:chemistry}
\end{figure}

Fig.~\ref{fig:results:chemistry} compares the complete Halo 08 abundance distributions. Each catalogue is normalised separately, using one contribution per tracer. The joint diagrams use 0.05 dex bins in $[\mathrm{Fe/H}]$ and 0.025 dex bins in $[\alpha/\mathrm{Fe}]$. Both catalogues contain descending abundance sequences, but their relative contributions differ. Material at low metallicity and high alpha abundance is more prominent in the PyMGC3 selection. This difference is easier to see in the joint diagram than in a metallicity distribution alone.

To quantify this difference, the one-dimensional $[\mathrm{Fe/H}]$ and $[\alpha/\mathrm{Fe}]$ distributions each use 39 equal bins spanning the full range of the whole halo, and the joint distribution uses the bins of Fig.~\ref{fig:results:chemistry}. We normalise each histogram to unit total and sum the smaller of the two fractions in every common bin. This binned overlap is one for identical distributions and zero for distributions with no common occupied bins. Across the eleven halos its median is 81.3 per cent for $[\mathrm{Fe/H}]$ and 84.0 per cent for $[\alpha/\mathrm{Fe}]$, but 54.1 per cent for their joint distribution. For Halo 08 the corresponding overlaps are 82.2, 79.5 and 61.6 per cent. These are distribution overlaps, which differ from the exact particle overlaps in Table~\ref{tab:results:eleven_halos}. As described in Section~\ref{sec:data:metadata}, these abundance labels come from the halo model's enrichment prescriptions \citep{Font2006}.

\subsection{The upper abundance band}
\label{sec:results:upper}

We define the upper abundance band as the region $[\mathrm{Fe/H}]<-2.5$ and $[\alpha/\mathrm{Fe}]>0.4$, marked in Fig.~\ref{fig:results:chemistry}. This is a descriptive region used after selection. In Halo 08 it contains 258 of the 97,517 VelPCA tracers and 2,275 of the 133,291 PyMGC3 tracers. The PyMGC3 fraction is therefore 6.45 times the VelPCA fraction. The same contrast appears across the sample. In every halo, the PyMGC3 catalogue has the larger fraction of its tracers inside the upper abundance band, although the difference is small in Halo 07. The PyMGC3 fraction is also similar to that of the complete radial sample in every halo, whereas the VelPCA fraction is lower in all eleven.

Progenitor records connect this contrast to the debris populations. Of the 2,275 PyMGC3 tracers inside the upper abundance band in Halo 08, 2,117 come from systems accreted at least 10~Gyr ago ($1\,\mathrm{Gyr}=3.156\times10^{16}$~s). This is expected in these models. Stars with low $[\mathrm{Fe/H}]$ and high $[\alpha/\mathrm{Fe}]$ formed early, in satellites enriched mainly by Type II supernovae, and such satellites were mostly accreted and disrupted long ago \citep{Robertson2005,Font2006}. Their debris has had time to phase mix, whereas coherent spatial substructure mainly traces more recent accretion \citep{BullockJohnston2005,Johnston2008}. In every halo, the band tracers of the complete radial sample come from early-accreted progenitors much more often than the remaining tracers. The upper abundance band is therefore expected to be dominated by phase-mixed debris rather than by coherent streams, and a selection that follows streams should hold a smaller share of band tracers than the halo as a whole.

We tested this expectation directly by comparing each band tracer with its neighbours in the complete radial sample, using positions and velocities only. We call a band tracer stream-like if it moves coherently with its nearest neighbours, as the tracers in the tidal tails of progenitors 471 and 424 in Halo 08 do, and does not lie in a compact concentration. We measure this as the fraction of its 64 nearest tracers whose velocity differs from its own by at most 30~km\,s$^{-1}$, and call the tracer coherent if this fraction is at least 0.45, a value that 95 per cent of the tracers in those two tails reach. Such a concentration is a group found with the density rule of Section~\ref{sec:results:compact} that has at least 200 tracers, has 90 per cent of them within 5 kpc of its centre, and has a ratio of at least 0.3 between its shortest and longest principal axes. In all eleven halos, most PyMGC3 band tracers are not stream-like. In Halo 08, most of them also lie outside local overdensities, their nearest tracers from the same progenitor are typically far away and move with very different velocities, and a small part lies in compact bound bodies. Most of the additional PyMGC3 material in this band therefore behaves as expected for phase-mixed debris, not as stream-like structure. In all but one halo, most VelPCA band tracers are stream-like, and despite its much smaller band population, VelPCA contains more stream-like band tracers than PyMGC3 in nine of the eleven halos.

\subsection{A second simulation: the Aquarius stellar halos}
\label{sec:results:aquarius}

In the Bullock--Johnston models, each satellite falls into a smooth host potential that grows with time. To test VelPCA on halos built in a different way, we applied both methods to two stellar halos from the Aquarius Project \citep{Springel2008}. These are high-resolution dark-matter simulations of Milky Way-sized halos, run inside a full cosmological volume. Their satellites form, fall in and are disrupted together. Stars were added afterwards by tagging the most tightly bound dark-matter particles of each satellite with the stellar populations of a semi-analytic model \citep{Cooper2010}. We use the public release of these stellar halos \citep{Pu2025} for the halos Aq-C and Aq-E, without changing the data.

The positions in the release are centred on the host halo. We subtracted the mass-weighted mean velocity of all particles within 20 kpc of the centre, so that velocities are measured in the frame of the host. We used the same $50<R\leq300$ kpc shell, which holds 4,155,559 tracers in Aq-C and 5,707,781 in Aq-E, each counted once. Both methods used the settings of this paper without retuning. The percentile cut on the twelfth-neighbour distance, the only VelPCA setting that differs between the Bullock--Johnston halos, was set to 76, the median of the values in Table~\ref{tab:method:knn}. This value was fixed before either method was run. The release gives the progenitor of each tracer, and tells whether it lies in a surviving satellite or has been stripped into the host halo. We call these tracers bound and stripped. As before, these labels are used only after selection. The release has no chemical abundances, so this test uses shape, progenitors and binding only.

Streams are made of stripped material, so we compare the stripped tracers first. In Aq-C, VelPCA selects 465,398 stripped tracers and PyMGC3 selects 120,539, which are 33.7 and 8.7 per cent of the stripped tracers in the shell. In Aq-E, the numbers are 30,757 and 15,962, or 17.1 and 8.9 per cent. VelPCA therefore selects 3.9 and 1.9 times as many stripped tracers as PyMGC3. Its catalogues also come from fewer progenitors. The five largest progenitors contribute 90.2 per cent of the VelPCA catalogue and 67.9 per cent of the PyMGC3 catalogue in Aq-C, and 99.999 and 84.4 per cent in Aq-E. The 25 VelPCA components of Aq-C with at least 200 tracers have a median dominant-progenitor fraction of 99.998 per cent.

Surviving satellites without a stripped tail again separate the two methods. We call a satellite tailless if the stripped tracers of its progenitor in the shell number less than 1 per cent of its bound tracers. In Aq-E, the 60 tailless satellites hold 3,869,945 tracers. PyMGC3 selects 1,095,616 of them, which make up 73 per cent of its catalogue, while VelPCA selects none. In Aq-C, the 43 tailless satellites hold 1,392,164 tracers. PyMGC3 selects 393,819 of them, or 41 per cent of its catalogue. VelPCA selects 44,589, all from two satellites, each lying on the stream of a different progenitor. Their tracers are typically within 0.25 kpc of that stream, and their mean velocities differ from the mean velocity of the nearby stripped stream tracers by no more than about the velocity spread of those tracers. In position and velocity they therefore follow the stream, and VelPCA keeps them with it. Apart from these two, VelPCA keeps bound tracers only where a satellite core is attached to its own stripped trail, as in the Bullock--Johnston halos.

\begin{figure}[p]
\centering
\includegraphics[width=\textwidth,height=.86\textheight,keepaspectratio]{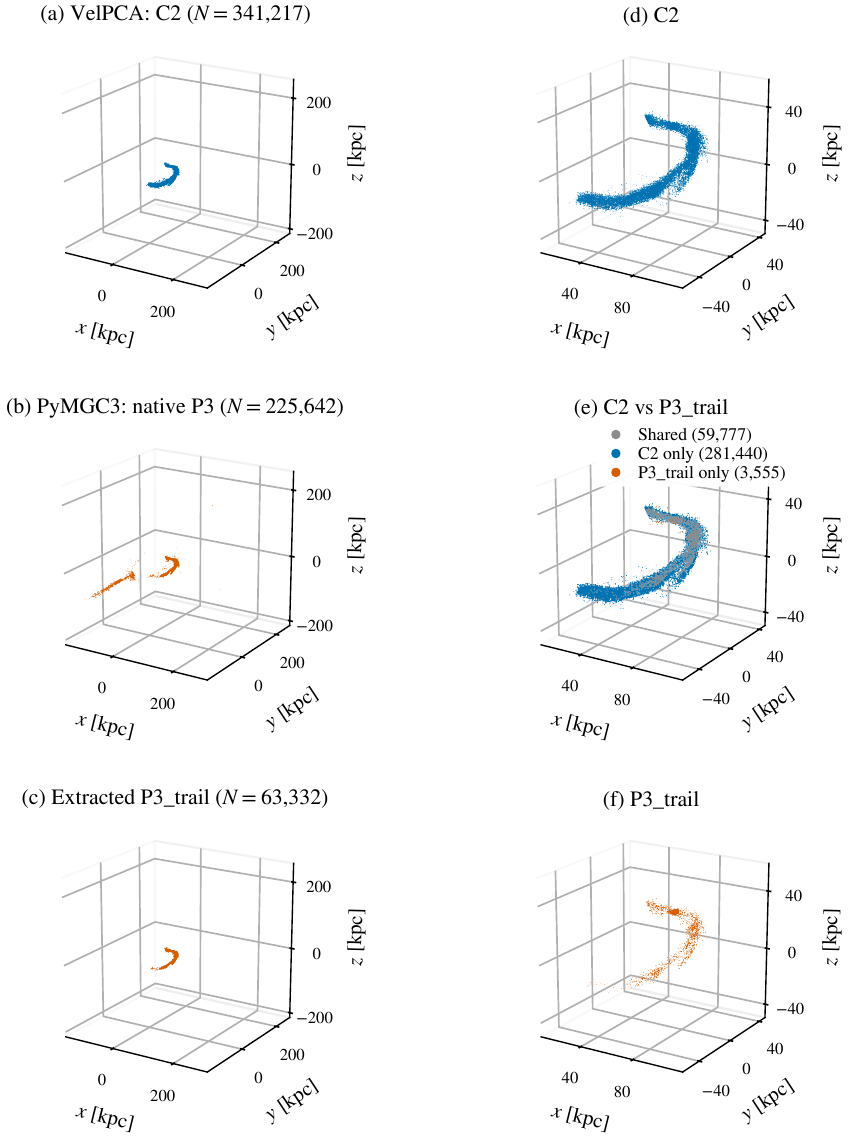}
\caption{A trail in the Aquarius halo Aq-C, shown as in Fig.~\ref{fig:results:curved}. Panels (a), (b) and (c) show VelPCA component C2, the complete native PyMGC3 peak P3 and the feature P3\_trail extracted from that peak, on common three-dimensional axes. Panels (d) and (f) show C2 and P3\_trail on axes zoomed in on the trail, and panel (e) compares their tracer memberships on the same axes. Grey tracers belong to both, blue tracers only to C2 and orange tracers only to P3\_trail. The legend gives the counts. All panels use the same viewing angle. Every tracer of C2 and P3\_trail lies inside the zoom.}
\label{fig:results:aquarius}
\end{figure}

Fig.~\ref{fig:results:aquarius} shows one Aq-C structure, made in the same way as Fig.~\ref{fig:results:curved}. The labels follow Section~\ref{sec:results:benchmark}, but are counted within Aq-C: C2 is the second-largest VelPCA component of Aq-C, and P3 is peak 3 in the PyMGC3 peak list of Aq-C. C2 contains 341,217 tracers, 99.96 per cent of them from one progenitor, and about half of them are stripped. The native PyMGC3 peak that shares the most tracers with C2 is P3. It contains 225,642 tracers, but only 29.2 per cent of them come from the progenitor of C2. Most of the peak, 70.6 per cent, comes from a different satellite. The trail extracted from this peak with the same procedure as P6\_trail (\ref{app:pymgc3}), called P3\_trail, contains 63,332 tracers, 99.9 per cent of them from the progenitor of C2, but it covers only part of the structure. Of all stripped tracers of this progenitor in the shell, C2 contains 30.7 per cent, P3 contains 4.8 per cent and P3\_trail contains 4.3 per cent.

The Aquarius halos were not used to develop VelPCA, and none of its settings were changed for them. In both halos, VelPCA selects more of the stripped material than PyMGC3. As in the Bullock--Johnston halos, its components come mainly from single progenitors, and it leaves out almost all of the tailless satellites that make up a large part of the PyMGC3 catalogues.

\section{Discussion and conclusions}
\label{sec:discussion}

\subsection{Comparison of the two methods}\label{sec:disc:compare}

We have presented VelPCA, a method that selects stream-like structures from the positions and velocities of halo tracers. It measures the local spatial shape with PCA at two neighbourhood scales and checks whether neighbouring tracers move coherently, without fitting orbits in an assumed potential. We applied it to eleven Bullock--Johnston stellar halos in the $50<R\leq300$ kpc shell and compared the result with the full-velocity mGC3 selection of PyMGC3 for the same input tracers. Progenitor identities, chemical abundances and binding records were used only after selection, to examine what each method selects. We then repeated the comparison on two Aquarius stellar halos with unchanged settings (Section~\ref{sec:results:aquarius}).

The two methods select very different memberships from the same input. Across the eleven halos they share 308,170 tracers, which is only 28.75 per cent of the VelPCA catalogue and 19.63 per cent of the PyMGC3 catalogue (Table~\ref{tab:results:eleven_halos}). The difference is mainly one of morphology. VelPCA returns separate connected components, and many of them are extended trails that bend through the halo. A PyMGC3 peak instead groups all tracers that agree with one pole. For example, in Halo 02 VelPCA returns the curved trail C5 directly as one component, with 99.93 per cent of its tracers from progenitor 17. In PyMGC3 the same trail is only part of peak P6, together with material spread through the halo, and a separate extraction step is needed to obtain it. In another example from the same halo, component C9 is absent from PyMGC3: none of its 2,810 progenitor-27 tracers occurs in the PyMGC3 catalogue.

Besides trails, the PyMGC3 catalogue contains two other kinds of material. The first is compact surviving satellites. In Halos 02 and 08, which we examined in detail, sixteen such bodies hold 93,642 PyMGC3 tracers, or 39.3 and 24.7 per cent of the PyMGC3 catalogues of these two halos, and VelPCA contains none of their tracers. In these two halos, VelPCA keeps still-bound tracers only in the cores of satellites that are attached to their own stripped trails. The second is debris spread widely through the halo near the plane of a pole. Its effect is seen in the chemical abundances, in the upper abundance band. This band is the low-metallicity, high-alpha region $[\mathrm{Fe/H}]<-2.5$ and $[\alpha/\mathrm{Fe}]>0.4$ of the joint abundance diagram (Section~\ref{sec:results:upper}). The band holds only a small fraction of either catalogue. In every halo, this fraction is larger for PyMGC3 than for VelPCA and similar to that of the complete radial sample, and most of the PyMGC3 band tracers are not stream-like in a test based on positions and velocities. This is the behaviour expected for early-accreted, phase-mixed debris.

The progenitor and chemical diagnostics show the same difference. The median dominant-progenitor fraction of VelPCA components is 99.9 to 100.0 per cent in every halo, compared with 68.7 to 91.4 per cent for PyMGC3 peaks (Table~\ref{tab:results:eleven_halos}). Across the eleven halos, the median overlap of the joint $[\mathrm{Fe/H}]$--$[\alpha/\mathrm{Fe}]$ distributions of the two catalogues is 54.1 per cent, although their one-dimensional distributions overlap by 81.3 and 84.0 per cent. A comparison based on metallicity alone would therefore hide much of the difference between the two catalogues.

The difference follows from what each method measures. In mGC3, a tracer adds to the count of a pole when both its position and its velocity lie within the adopted tolerances of that pole's great-circle plane \citep{Mateu2011}. A peak therefore collects all tracers that move in nearly the same orbital plane, whatever their spatial arrangement within that plane. The stars of a surviving satellite share the plane of its orbit, so a bound body can contribute strongly to a peak. Debris that has spread along and across its orbit can also remain close to the same plane, and it is then collected together with any stream in that plane. VelPCA instead asks a local question: whether the neighbourhood of a tracer is elongated, and whether neighbouring tracers move coherently. A round satellite is not selected by the full set of shape and velocity tests, and these tests are designed to reject widely spread debris. Thus mGC3 groups tracers by orbital plane, while VelPCA selects the structures themselves.

\subsection{Limitations}\label{sec:disc:limits}

The halos provide progenitor labels but no stream-membership labels, so we cannot quote a calibrated completeness or purity for the stream population. The tests use the full simulated positions and velocities, without observational errors or missing measurements. All settings are shared across the eleven halos, except the percentile cut on the twelfth-neighbour distance, which differs between halos (Table~\ref{tab:method:knn}). The spatial and velocity scales in these settings, such as linking distances in kpc and velocity limits in km\,s$^{-1}$, were chosen for these simulations, and another simulation or a survey may need them to be chosen again. The approach itself, local spatial shape combined with local velocity coherence, does not depend on these models. VelPCA is also designed for elongated structures; shells and phase-mixed debris are not its target. The halo-by-halo comparison with PyMGC3 also shows a limitation. In some cases, an elongated structure that appears continuous in the PyMGC3 catalogue is selected by VelPCA only in part, as separate pieces or without part of its length. The opposite also occurs: VelPCA selects elongated structures that are absent from the PyMGC3 catalogue, as in the case of C9 (Section~\ref{sec:results:structures}).

\subsection{Sensitivity to the settings}\label{sec:disc:sensitivity}

\begin{figure}[p]
\centering
\includegraphics[width=\textwidth,height=.86\textheight,keepaspectratio]{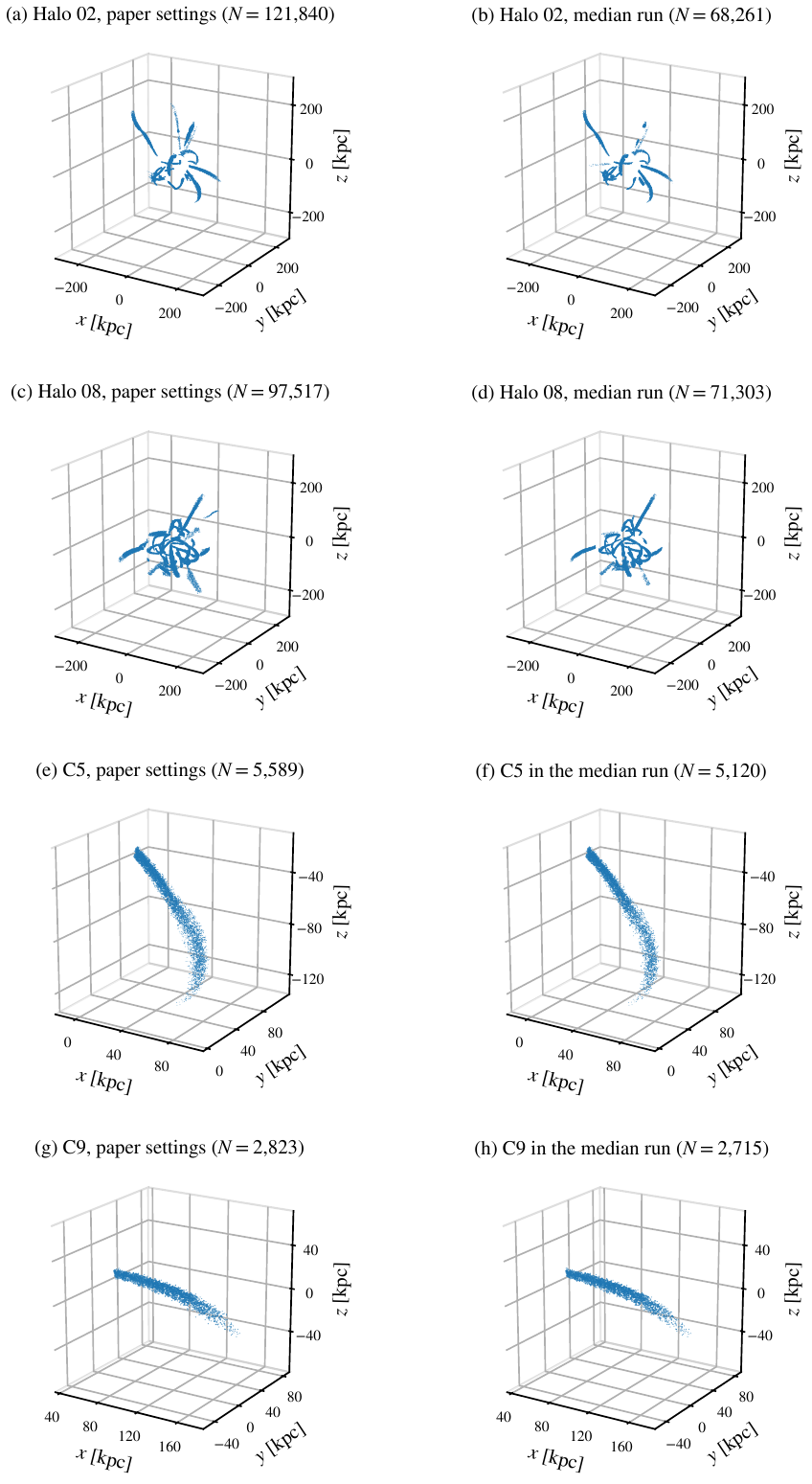}
\caption{The selection of this paper compared with the median run of the second sensitivity test, in which 244 to 246 numbers of the code were changed together by 20 per cent. Panels (a) to (d) show the whole selections of Halos 02 and 08 between 50 and 300 kpc. Panels (e) to (h) show C5 and C9 of Halo 02, and the median-run component that holds most of the tracers of each. Each pair of structure panels uses the same three-dimensional axes.}
\label{fig:disc:median}
\end{figure}

To test how strongly the results depend on the settings, we reran VelPCA on Halos 02 and 08, in two ways. The settings used in this paper were fixed before these tests, and PyMGC3 was not rerun. Each test run is compared with the VelPCA selection of this paper.

In the first test, eight settings were changed one at a time, each to 20 per cent below and 20 per cent above the value used in this paper. They are the two PCA neighbourhood sizes of 24 and 96 neighbours; the inner and outer values of $g_{12}$ and $q_{12}-1$; the percentile cut on the twelfth-neighbour distance; the minimum validation fractions of 0.30 and 0.45; the minimum length-to-width ratio of the path selection, which became four and six instead of five; and the three shape limits of the recovery step, $f_1\geq0.60$, $\sqrt{\lambda_1/\lambda_2}\geq1.6$ (changed to 1.48 and 1.72, since the change applies to its excess above one) and $4\sqrt{\lambda_1}\geq8$ kpc. Paired values were changed together. This gives 16 runs for each halo. In all 32 runs, the median dominant-progenitor fraction of the VelPCA components was between 99.96 and 100.0 per cent. The PyMGC3 values for these halos are 84.4 and 75.7 per cent (Table~\ref{tab:results:eleven_halos}). No tracer of the sixteen compact objects (Section~\ref{sec:results:compact}) was selected, and C5 and C9 remained single components in every Halo 02 run. The percentile cut had the largest effect. Lowering it by 20 per cent changed 62 per cent of the Halo 02 selection, counting the tracers lost and added. This is the one setting that is already chosen separately for each halo (Table~\ref{tab:method:knn}). Every other change kept at least 84 per cent of the selection of this paper. In five Halo 08 runs, one component joined material mainly from two neighbouring progenitors, and its dominant-progenitor fraction fell below 90 per cent.

In the second test, nearly every number in the code was moved at the same time, up or down by 20 per cent, with the direction chosen at random for each number. The five inner edges of the radial density bins were moved together, by 10 per cent. Angles, ratios and fractions were changed in a way that keeps them valid, for example by changing the excess of a ratio above one. In each run, 244 to 246 of the 276 numbers in the code changed. These include the settings that decide the selection, but also safety limits and fixed conventions, so this test changes far more than any single setting. We made 20 such runs for each halo. The amount selected then varied widely, from 11,787 to 188,339 tracers in Halo 02 and from 38,787 to 132,978 in Halo 08. The three smallest Halo 02 selections all had the percentile cut lowered to 64. The kind of material selected did not change. In all 40 runs, the median dominant-progenitor fraction stayed between 99.6 and 100.0 per cent, no tracer of the sixteen compact objects was selected, and C5 and C9 were found in every Halo 02 run. In 17 of the 40 runs, at least one component joined material from neighbouring progenitors. Fig.~\ref{fig:disc:median} shows a typical run. For each halo we took the median run, defined before plotting as the lower of the two middle runs when the 20 runs are ordered by the number of tracers selected. It selects 68,261 tracers in Halo 02 and 71,303 in Halo 08, and keeps 45.5 and 64.4 per cent of the selection of this paper. It shows the same thin trails in the same places, and the median dominant-progenitor fraction of its components is 100.0 per cent in both halos. One of its Halo 02 components joins material from progenitors 23 and 21. In the Halo 02 median run, C5 is one component of 5,120 tracers, all from progenitor 17, which holds 5,027 of the 5,589 tracers of C5. C9 is one component of 2,715 tracers, 99.9 per cent from progenitor 27, which holds 2,699 of its 2,823 tracers. The settings therefore control how much VelPCA collects, but not what kind of structure it selects.

\subsection{Future work}\label{sec:disc:future}

In future, we plan to apply VelPCA to other simulations and to data from surveys such as Gaia~\citep{Gaia2016}. Real data have measurement errors, and many stars do not have full velocities, so the method will need to be adapted to such data. We have also developed a version of the method that uses only positions. It is not part of this work. Its spatial selection performs better than the spatial stage of VelPCA, and it may be used to improve VelPCA in future.

\subsection{Conclusions}\label{sec:disc:conclusions}

Our main conclusions are as follows.
\begin{enumerate}
\item VelPCA selects elongated structures from the local spatial shape of the tracer distribution and the local coherence of their velocities, without fitting orbits in an assumed potential.
\item In eleven Bullock--Johnston halos, VelPCA and PyMGC3 select very different memberships from the same input. The shared tracers are 28.75 per cent of the VelPCA catalogue and 19.63 per cent of the PyMGC3 catalogue.
\item VelPCA returns elongated structures as separate connected components. A PyMGC3 peak groups tracers by orbital plane, so a trail can be collected together with debris spread through the halo, and a separate step is needed to extract it.
\item In Halos 02 and 08, sixteen compact surviving satellites hold 39.3 and 24.7 per cent of the PyMGC3 catalogues, and VelPCA contains none of their tracers. There, VelPCA keeps still-bound tracers only in satellite cores that are attached to their own stripped trails.
\item The median dominant-progenitor fraction is 99.9 to 100.0 per cent for VelPCA components and 68.7 to 91.4 per cent for PyMGC3 peaks. The median overlap of the joint $[\mathrm{Fe/H}]$--$[\alpha/\mathrm{Fe}]$ distributions of the two catalogues is 54.1 per cent, while the one-dimensional distributions overlap by 81.3 and 84.0 per cent. Metallicity alone therefore hides much of the difference.
\item The upper abundance band holds only a small fraction of either catalogue. In every halo, this fraction is larger for PyMGC3 than for VelPCA and close to that of the complete radial sample. In every halo, most of the PyMGC3 band tracers are not stream-like in a test based on positions and velocities, as expected for phase-mixed debris.
\item When the settings are changed by 20 per cent, one at a time or all together, the amount selected changes, but the median dominant-progenitor fraction stays at 99.6 per cent or above and no compact satellite is selected.
\item With unchanged settings, the same contrasts appear in two Aquarius stellar halos. VelPCA selects 3.9 and 1.9 times as many stripped tracers as PyMGC3, and almost none of the tailless satellites that make up 41 and 73 per cent of the PyMGC3 catalogues.
\item The tests use simulated halos without observational errors and without stream-membership labels, so no calibrated completeness or purity can be quoted. Applying VelPCA to survey data will need the method to be adapted.
\end{enumerate}

\appendix
\setcounter{figure}{0}
\setcounter{table}{0}
\renewcommand{\theHfigure}{app.\arabic{figure}}
\section{Full-halo selections of the other nine halos}
\label{app:ninehalos}

\begin{figure}[p]
\centering
\includegraphics[width=\textwidth,height=.86\textheight,keepaspectratio]{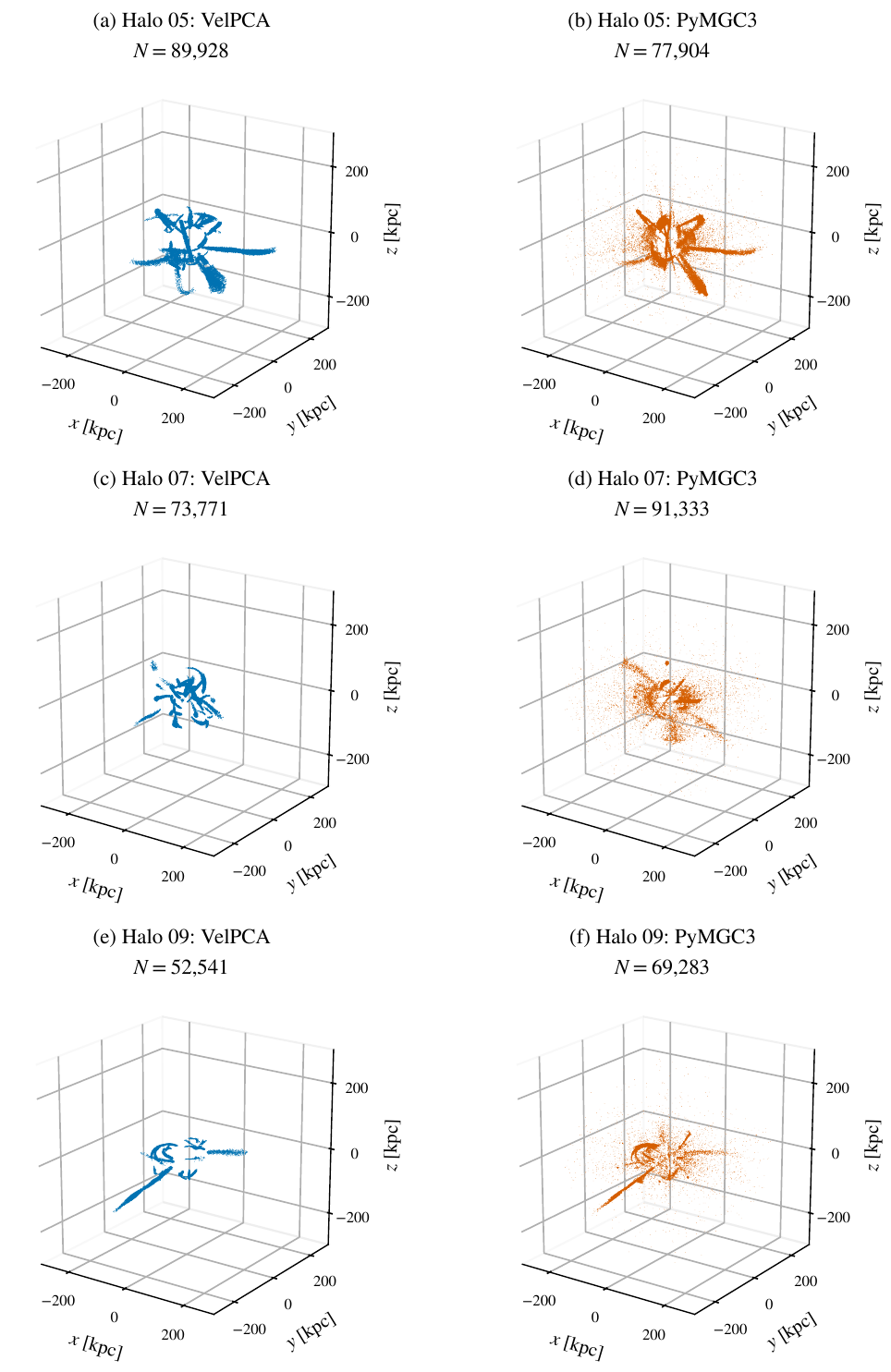}
\caption{Full three-dimensional selections in Halos 05, 07 and 09, made as in Fig.~\ref{fig:results:whole_halo}. VelPCA is blue (left) and PyMGC3 is orange (right).}
\label{fig:app:nine1}
\end{figure}

\begin{figure}[p]
\centering
\includegraphics[width=\textwidth,height=.86\textheight,keepaspectratio]{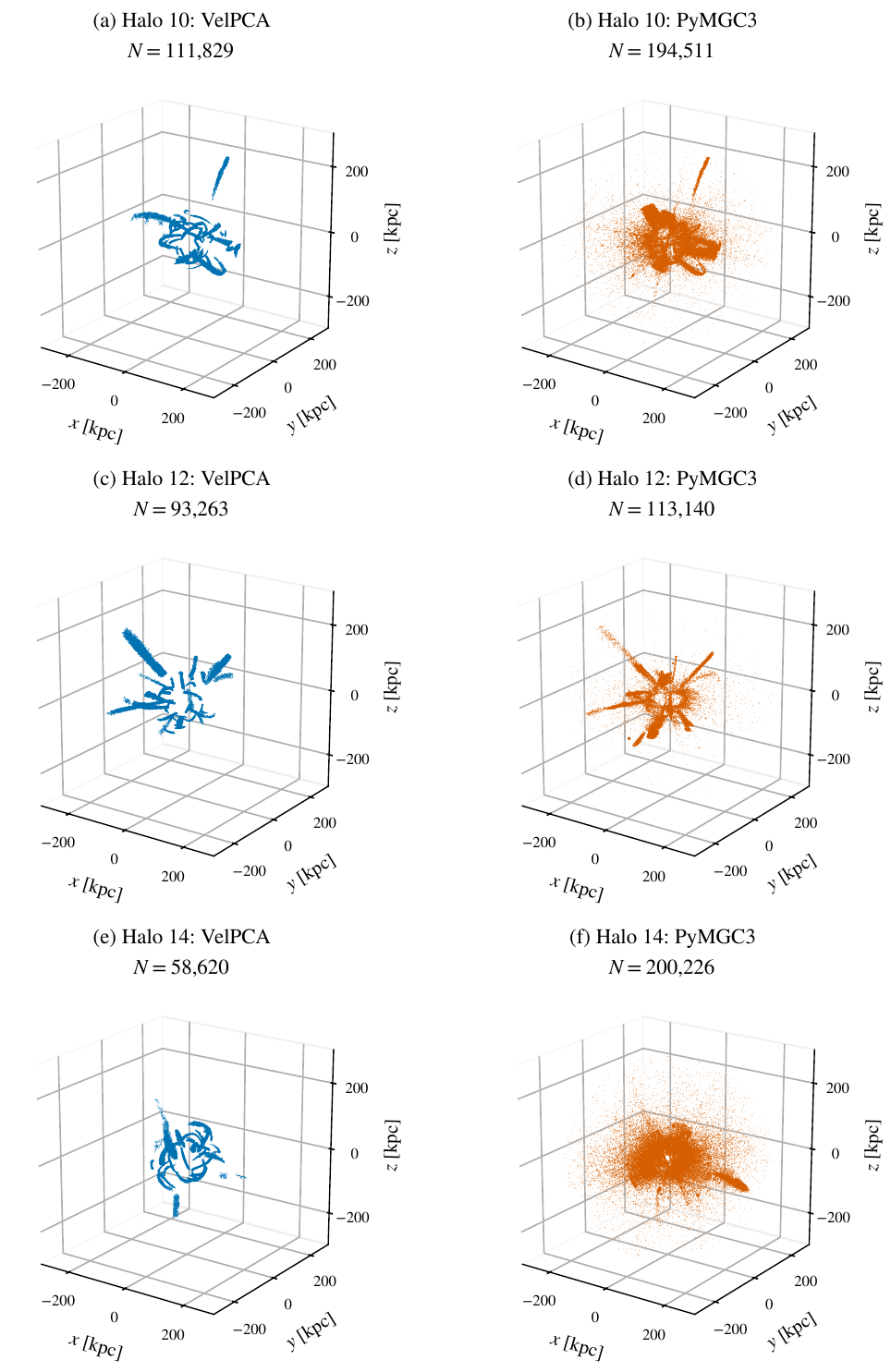}
\caption{Full three-dimensional selections in Halos 10, 12 and 14, made as in Fig.~\ref{fig:results:whole_halo}. VelPCA is blue (left) and PyMGC3 is orange (right).}
\label{fig:app:nine2}
\end{figure}

\begin{figure}[p]
\centering
\includegraphics[width=\textwidth,height=.86\textheight,keepaspectratio]{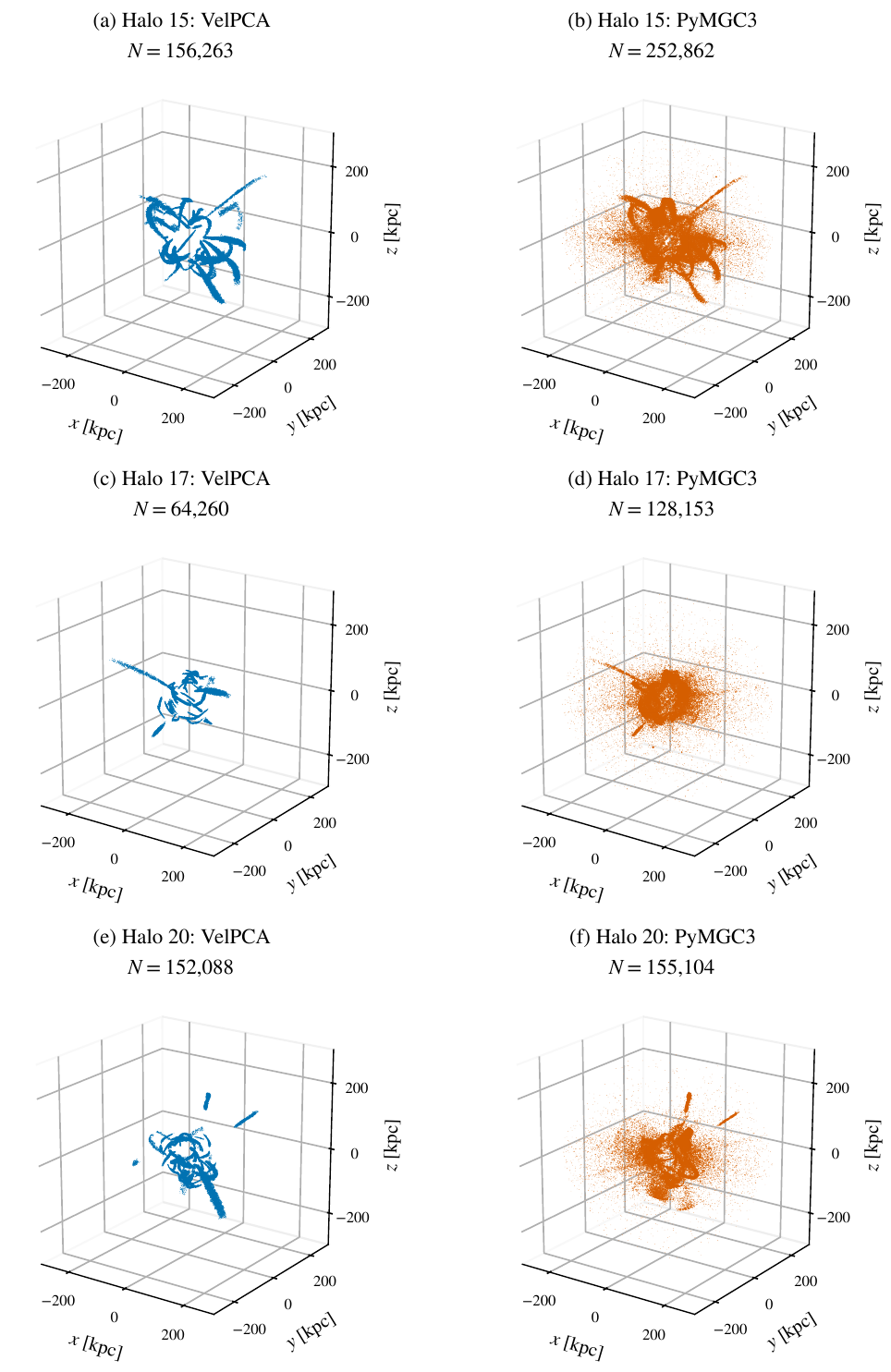}
\caption{Full three-dimensional selections in Halos 15, 17 and 20, made as in Fig.~\ref{fig:results:whole_halo}. VelPCA is blue (left) and PyMGC3 is orange (right).}
\label{fig:app:nine3}
\end{figure}

Figs.~\ref{fig:app:nine1}, \ref{fig:app:nine2} and~\ref{fig:app:nine3} show the complete VelPCA and PyMGC3 selections in Halos 05, 07, 09, 10, 12, 14, 15, 17 and 20. They are made in the same way as Fig.~\ref{fig:results:whole_halo}: every selected tracer is plotted, with the same axes and viewing direction in every panel. The tracer counts are those of Table~\ref{tab:results:eleven_halos}.

\section{PyMGC3 settings and feature extraction}
\label{app:pymgc3}

In mGC3, each trial pole defines a plane through the Galactic centre. A tracer contributes to the pole count when both its position and velocity lie within the adopted angular tolerances of that plane. The position and velocity tolerances are each $1.5^\circ$, and the pole grid has a spacing of $1^\circ$.

Peaks are found on an unsharp-masked pole-count map with the FellWalker procedure \citep{Berry2015}. The map is resampled onto a grid of 500 pixels per side. The unsharp mask subtracts a 60-pixel median filter, and the local background spread is measured in a 20-pixel ring around that window. A peak is kept if more than five of its pixels reach five sigma and also have at least half of the largest unsharp-masked count in the peak. The other settings are a maximum jump of four pixels and a minimum dip of 2.0. These settings are fixed across all eleven halos, and no detected peak is manually rejected. The observer conversion uses a solar position of $(-8.34,0,0)$ kpc and velocity of $(11.1,252.24,7.25)$~km\,s$^{-1}$~\citep{Reid2014,Schoenrich2010}. The combined PyMGC3 catalogue counts each tracer only once.

For P6\_trail, the extraction first grouped positions into spatial cells and used occupancy-capped local covariance measurements to identify elongated neighbourhoods and their tangent directions. Compatible nodes were linked in a spatial graph, and paths were obtained from its minimum spanning trees. After smoothing each path, tracers were assigned to a tube whose radius was set by the local transverse spread within the adopted width limits. For each tube, the score of a tracer was the smallest value, over the path segments, of its distance to a segment divided by the tube radius at its closest point on that segment. A tracer was assigned to the tube with the smallest score if that score was at most one, and otherwise remained unassigned. Progenitor identities, chemistry and velocities were not used to extract this feature.

\clearpage
\section*{CRediT authorship contribution statement}
\textbf{Harsh Singh:} Conceptualization, Methodology, Software, Validation, Formal analysis, Investigation, Data curation, Visualization, Writing -- original draft, Writing -- review \& editing.

\section*{Declaration of competing interest}
The author declares that he has no known competing financial interests or personal relationships that could have appeared to influence the work reported in this paper.

\section*{Data availability}
The Bullock--Johnston stellar-halo models used in this work are publicly available \citep{BullockJohnston2005,Robertson2005,Font2006}. We used the satellite EBF files distributed with the Galaxia data \citep{Sharma2011} (\url{https://galaxia.sourceforge.net}). The same eleven halos are also available as text files at \url{http://user.astro.columbia.edu/~kvj/halos/}. The Aquarius stellar halos are publicly available from the release of \citet{Pu2025} \citep[dataset:][]{PuCooper2024}.
The VelPCA and PyMGC3 catalogues produced in this work are publicly available on Zenodo \citep[dataset:][]{Singh2026data}.

\section*{Code availability}
The VelPCA code used in this work is publicly available on GitHub (\url{https://github.com/HunterKiller1804/VelPCA}) and archived on Zenodo \citep[software:][]{Singh2026code}.

\section*{Funding}
This research did not receive any specific grant from funding agencies in the public, commercial, or not-for-profit sectors.

\section*{Acknowledgements}
We thank J. S. Bullock and K. V. Johnston for making their stellar-halo models publicly available, and S. Sharma and collaborators for the Galaxia data release that distributes them. This work used the Python packages NumPy, SciPy, pandas, Matplotlib and scikit-learn, and the PyMGC3 package.

The author acknowledges B. Pandey for suggesting the application of local PCA to stellar halos, for research guidance and for comments on an earlier draft of the manuscript. The VelPCA method, analysis and manuscript were developed and completed by the author.

\section*{Declaration of generative AI and AI-assisted technologies in the manuscript preparation process}
During the preparation of this work the author used ChatGPT (OpenAI; GPT-5 to GPT-6.3 Astra) and Claude (Anthropic; Claude Opus 5.5) in order to help find relevant literature, and to draft and review the text in discussion with him. The same tools wrote most of the code under his direction (Section~\ref{sec:method:implementation}). The method design, the tests and the scientific decisions are his. After using these tools, the author reviewed and edited the content as needed, revised every section of the text, and takes full responsibility for the content of the published article.

\bibliographystyle{elsarticle-harv}
\bibliography{references}

\end{document}